\documentclass[preprint,12pt,authoryear,a4paper]{elsarticle}
\usepackage[a4paper,hmargin=2.2cm,vmargin=2.5cm]{geometry}
\usepackage{iftex}
\ifPDFTeX
  \usepackage[T1]{fontenc}
  \usepackage[utf8]{inputenc}
\fi
\usepackage{lmodern}
\usepackage{amsmath}
\usepackage{graphicx}
\usepackage{tikz}
\usetikzlibrary{positioning,arrows.meta,calc,shapes.misc,decorations.pathreplacing}
\usepackage{xurl}
\usepackage[hidelinks]{hyperref}
\usepackage{booktabs}
\usepackage{array}
\usepackage{placeins}
\usepackage{xcolor}
\usepackage{lineno}
\usepackage{pdfpages}
\makeatletter
\def\ps@pprintTitle{%
  \let\@oddhead\@empty\let\@evenhead\@empty
  \def\@oddfoot{}%
  \let\@evenfoot\@oddfoot}
\makeatother

\newcommand{\arbNOtwoYtwentytwo}{23.6}

\newcommand{\arbNOfourYtwentytwo}{5.9}

\newcommand{\arbRatioNOtwoNOfourYtwentyfive}{4.3}
\newcommand{\biasMean}{0.90}
\newcommand{\biasMin}{0.46}
\newcommand{\biasMax}{1.14}
\newcommand{\biasFirstYear}{2015}
\newcommand{\biasLastYear}{2025}

\newcommand{\lostRepurposing}{1{,}638}

\newcommand{\beYear}{2025}

\newcommand{\vodYear}{2025}
\newcommand{\vodFirstYear}{2021}

\newcommand{\vodTestSdLow}{0.01}
\newcommand{\vodTestSdHigh}{0.05}

\newcommand{\vodMinlfp}{1}
\newcommand{\vodMinYearlfp}{2021}
\newcommand{\vodMaxlfp}{271}
\newcommand{\vodMaxYearlfp}{2023}

\newcommand{\mapPartialYear}{2026}

\newcommand{\processingCostnmc}{406}

\newcommand{\recycleNetlfp}{$-$415}
\newcommand{\processingCostlfp}{504}
\newcommand{\netBeNOonelfp}{0.94}

\newcommand{\nofYear}{2025}
\newcommand{\nofFirstYear}{2021}

\newcommand{\nofRatioAllMin}{23}
\newcommand{\nofRatioAllMax}{70}

\newcommand{\reqYear}{2025}
\newcommand{\reqSohEighty}{0.80}
\newcommand{\reqGrossnmcEighty}{30.8}

\newcommand{\reqNetnmcEighty}{29.2}

\newcommand{\reqGrosslfpEighty}{28.4}

\newcommand{\reqNetlfpEighty}{26.4}

\newcommand{\reqSohNinetyFive}{0.95}
\newcommand{\reqGrossnmcNinetyFive}{19.0}

\newcommand{\reqGrosslfpNinetyFive}{16.9}

\newcommand{\reqBenchRevenue}{36.8}
\newcommand{\reqBenchBelfp}{0.76}
\newcommand{\reqBenchBenmc}{0.77}

\newcommand{\priorSdLow}{0.05}
\newcommand{\priorSdHigh}{0.12}

\newcommand{\priorVodLfpMin}{0}
\newcommand{\priorVodLfpMax}{448}

\newcommand{\imbYear}{2025}

\newcommand{\imbBeKnownNOfourlfp}{0.73}

\newcommand{\imbBeKnownNOfivelfp}{0.91}

\newcommand{\imbRepeatBelowDaKnown}{every zone}
\newcommand{\imbKnownAboveDaKnown}{every zone}

\newcommand{\imbRepeatReuseZones}{no zone}

\newcommand{\nativeDays}{407}

\newcommand{\nativeGainSouth}{7\%}
\newcommand{\nativeGainNorth}{15\% to 16\%}

\newcommand{\parPackKwh}{50}
\newcommand{\parDod}{0.6}
\newcommand{\parEndSoh}{0.60}
\newcommand{\parEndSohLow}{0.50}
\newcommand{\parDodLow}{0.5}
\newcommand{\parDodHigh}{0.8}
\newcommand{\parDeclineLowPct}{10}
\newcommand{\parDeclineHighPct}{20}
\newcommand{\parPowerLow}{0.25}
\newcommand{\parAvailabilityPct}{90}
\newcommand{\parEolMeanLow}{0.60}
\newcommand{\parEolMeanHigh}{0.70}
\newcommand{\parBmsSd}{0.08}
\newcommand{\parStartSohRef}{0.80}
\newcommand{\parYearsRef}{3.5}

\newcommand{\parFade}{0.057}
\newcommand{\parRatePct}{8}

\newcommand{\parRateLowPct}{5}
\newcommand{\parRateHighPct}{12}
\newcommand{\parRep}{32.75}
\newcommand{\parRepLow}{27.2}
\newcommand{\parRepHigh}{38.3}
\newcommand{\parOm}{3}
\newcommand{\parPower}{0.5}
\newcommand{\parPowerReservation}{1.34}
\newcommand{\parFcrOffered}{0.373}
\newcommand{\parEnergyHours}{1.5}
\newcommand{\parFcrOfferedEnergyRule}{0.333}
\newcommand{\parNewPackUsd}{70}
\newcommand{\parNewPackPrevUsd}{127}
\newcommand{\parNewPackFallPct}{45}
\newcommand{\parReservationPct}{34}
\newcommand{\parLfpCu}{15.4}
\newcommand{\parLfpAl}{6.6}
\newcommand{\parNmcCu}{14.1}
\newcommand{\parNmcAl}{6.0}
\newcommand{\parUsableKwh}{24}
\newcommand{\parNewPackAllUsd}{108}
\newcommand{\parUsedDiscount}{0.75}
\newcommand{\parSys}{247}
\newcommand{\parEolMean}{0.65}
\newcommand{\parEolSd}{0.089}
\newcommand{\parTestSd}{0.03}
\newcommand{\parTestSdLow}{0.01}
\newcommand{\parTestSdHigh}{0.05}
\newcommand{\parNmcLi}{5}
\newcommand{\parNmcCo}{8.53}
\newcommand{\parNmcNi}{25.49}
\newcommand{\parLfpLi}{4.19}
\newcommand{\parRecLiPct}{50}
\newcommand{\parRecCoPct}{90}

\newcommand{\parLfpWhKg}{129}
\newcommand{\parNmcWhKg}{160}
\newcommand{\parMechCost}{1.3}

\newcommand{\mcFadeLow}{0.020}
\newcommand{\mcFadeHigh}{0.057}
\newcommand{\mcOmLow}{1.5}
\newcommand{\mcOmHigh}{4.5}

\newcommand{\mcShareNOtwolfp}{1}

\newcommand{\mcShareHighMax}{20}

\newcommand{\resYear}{2025}

\newcommand{\resRevenue}{46}

\newcommand{\resRevenuePeak}{59}
\newcommand{\resRevenuePeakYear}{2023}
\newcommand{\resDayAheadMax}{15.6}
\newcommand{\resDayAheadMaxZone}{NO2}
\newcommand{\resRatio}{2.9}
\newcommand{\resVolumeMw}{231}
\newcommand{\resPacksToFill}{25{,}800}

\newcommand{\resFullSystemTotal}{4}

\newcommand{\resBelfp}{0.72}
\newcommand{\resSharelfp}{21}
\newcommand{\resTestlfp}{128}
\newcommand{\resPerfectlfp}{146}

\newcommand{\resBenmc}{0.73}
\newcommand{\resSharenmc}{19}
\newcommand{\resTestnmc}{104}
\newcommand{\resPerfectnmc}{119}

\newcommand{\resLossRatioMin}{1.53}
\newcommand{\resLossRatioMax}{1.76}

\newcommand{\minSoh}{0.80}
\newcommand{\minYearsHigh}{30}
\newcommand{\minRangeLow}{3.5}
\newcommand{\minRangeHigh}{10}
\newcommand{\minDaNOonelfp}{8.0}
\newcommand{\minDaNOonenmc}{10.5}
\newcommand{\minDaNOtwolfp}{7.9}
\newcommand{\minDaNOtwonmc}{10.3}

\newcommand{\minReslfp}{2.0}
\newcommand{\minResLowlfp}{4.4}

\newcommand{\minResLowSoh}{0.70}

\newcommand{\rsensYear}{2025}

\newcommand{\rsensMeanRevenue}{62}

\newcommand{\rsensDeclineLowSharelfp}{19}

\newcommand{\rsensDeclineHighSharelfp}{15}

\newcommand{\rsensPowerLowSharelfp}{7}

\newcommand{\rsensNoReserveBelfp}{0.69}
\newcommand{\rsensNoReserveSharelfp}{33}

\newcommand{\rsensNoReserveRevenue}{61}

\newcommand{\rsensPriorLowTestlfp}{39}

\newcommand{\rsensPriorHighTestlfp}{325}

\newcommand{\rsensBmsTestlfp}{65}

\newcommand{\rsensEnergyRuleSharelfp}{17}

\newcommand{\rsensEnergyRuleRevenue}{41}

\newcommand{\rsensLifeTenSharelfp}{52}

\newcommand{\rsensRecoverySharelfp}{21}

\newcommand{\rsensRecoveryRequiredlfp}{28.6}
\newcommand{\rsensRecoveryRequirednmc}{31.2}

\newcommand{\rsensNewCellsSharelfp}{0}

\newcommand{\rsensCopperAlSharelfp}{20}

\newcommand{\rsensHeadroomPct}{38}
\newcommand{\rsensBmsAccesslfp}{63}
\newcommand{\rsensRecoveryDeltalfp}{0.2}
\newcommand{\rsensRecoveryDeltanmc}{0.4}
\newcommand{\rsensCopperAlRecyclelfp}{225}
\newcommand{\rsensMetalRatio}{8}

\newcommand{\ncMainNewEur}{62}
\newcommand{\ncMainKh}{0.49}
\newcommand{\ncMainResale}{22.6}
\newcommand{\ncMainBid}{$-$10.1}
\newcommand{\ncMainBelfp}{0.90}
\newcommand{\ncMainNeedlfp}{107}

\newcommand{\ncMainNeednmc}{146}

\newcommand{\ncPrevBelfp}{0.77}

\newcommand{\ncAllBelfp}{0.80}

\newcommand{\ncNoDiscountBelfp}{0.83}

\newcommand{\ncNoDiscountBenmc}{0.91}

\newcommand{\ncYear}{2025}

\newcommand{\daEarlyBefore}{2021}

\newcommand{\levSohMax}{0.95}

\hypersetup{pdftitle={Market rules and new-battery prices decide the value of used electric vehicle batteries},
  pdfauthor={My Thi Diem Phan, Dat Thanh Nguyen, Tuyen Trung Truong, Christian Oliver Ewald, Phuong Hoai Ha},
  pdfkeywords={second-life batteries, battery recycling, battery passport, state of health, frequency containment reserve}}

\begin{document}

\begin{frontmatter}

\title{Market rules and new-battery prices decide the value of used electric vehicle batteries}

\author[1]{My Thi Diem Phan\corref{cor1}}
\ead{diemmyphan@outlook.com}
\author[2]{Dat Thanh Nguyen}
\author[3]{Tuyen Trung Truong}
\author[4,5]{Christian Oliver Ewald}
\author[1]{Phuong Hoai Ha}
\cortext[cor1]{Corresponding author.}
\address[1]{Department of Computer Science, UiT The Arctic University of Norway, Hansine Hansens veg 54, 9019 Troms{\o}, Norway}
\address[2]{Faculty of Medicine, University of Oslo, Norway}
\address[3]{Department of Mathematics, University of Oslo, Norway}
\address[4]{Inland Norway University of Applied Sciences, Lillehammer, Norway}
\address[5]{University of Glasgow, Adam Smith Business School, Glasgow, UK}

\begin{abstract}
European Union rules grant buyers of used electric vehicle batteries access to state-of-health data, but such data
matter only if reuse as stationary storage can beat recycling. We compare the revenue that a used pack needs to be worth
more than its recovered metals with Norwegian electricity market revenue and new storage pack prices in \beYear{}.
Counting only battery costs and a conservative second life, a lithium iron phosphate (LFP) pack at a state of health of
\reqSohEighty{} needs \reqGrosslfpEighty{} euros per kWh of usable capacity and year. Day-ahead arbitrage falls short in
every bidding zone, while frequency containment reserve for normal operation earns the required revenue for the healthier packs,
\resSharelfp\% of LFP packs when their state of health is known. Reserve rules that limit the capacity a battery can sell
move this share more than the metal recovery targets. Against new stationary packs, reuse beats recycling only for LFP
packs above a state of health of \ncMainBelfp{}. With a conservative second life, a state-of-health test therefore has value only with reserve revenue
and without this competition. These results use upper-bound arbitrage revenue and reserve assumptions that favour reuse, and
rest on 21 end-of-life packs of one vehicle model. Battery data improve the choice only where market rules and
new-battery prices leave reuse near break-even, so data access, reserve market rules and support for reuse should be
considered together. An interactive app lets readers test their own settings
(\url{https://battery-routing.streamlit.app}).
\end{abstract}


\end{frontmatter}

\section{Introduction}

In Norway, battery electric vehicles made up 89\% of new passenger car sales in 2024 \citep{Thorne2026endoflife}, and
their batteries now reach the end of their first life in growing numbers. An earlier projection put the battery capacity
available for further use or recycling at 0.6 GWh in 2025 and 2.1 GWh in 2030 before losses \citep{Thorne2021estimating}.
Of the 3,788 electric vehicle batteries that entered the Norwegian end-of-life system in 2024, an estimated 36\% were
recycled, 39\% were sold for further use and 25\% were stockpiled or had an unknown disposition
\citep{Thorne2026endoflife}. Further use covers reuse in another vehicle as well as repurposing for stationary storage
\citep{Thorne2026endoflife}. In this study, reuse means repurposing a used pack for stationary storage, and the second life is the
period of that use.

The Battery Regulation of the European Union (EU) acts on both reuse and recycling \citep{EU2023battery}. The state of health is the
capacity that a battery has left as a share of its capacity when new, and it decides how long a used battery can serve as storage.
The Regulation sets targets for the recovery of lithium, cobalt and nickel from recycled batteries, which support recycling. It
also grants a person who has legally purchased a battery read-only access to its state-of-health data for purposes that include
repurposing, which supports reuse. It also requires new batteries to carry a battery passport, a digital record of their properties
that includes the state of health \citep{EU2023battery}. Access to these data can improve the choice between reuse and recycling only if reuse can beat
recycling for some batteries, and this depends on two prices that the Regulation does not set. These are the revenue that a used battery can earn in
the electricity market where it is installed and the price of the new batteries that it competes with. A European interview study proposes that the price range within which a
second-life battery can compete is bounded above by the price of a new battery, with a further discount for safety and the
shorter remaining life, and below by the recycling value \citep{Prenner2024barriers}. New battery pack prices fell in 2024
\citep{IEA2025outlook} and again in 2025 \citep{BNEF2025lithium}, but rose by 5\% in 2026 \citep{BNEF2026battery}.

Previous studies have estimated the flows of used batteries, described the actors of the end-of-life system and valued the
used battery itself. Flow models have projected the split between reuse and recycling through scenarios of reuse shares in
the EU \citep{AguilarLopez2024potential} or of storage demand in Japan and Norway \citep{Nishihara2026assessing}. Actor
studies have described the barriers and responsibilities in the Norwegian system \citep{Thorne2026endoflife} and the views of
industry experts and researchers \citep{Prenner2024barriers, Hallingstad2021towards}. Valuation studies have priced a
repurposed battery from the cost of a new battery that delivers the same service
\citep{Neubauer2015identifying, Lieskoski2024techno, Bach2025fair}. \citet{Bach2025fair} value a used pack as the better of
immediate recycling and repurposing followed by a second life, and find that repurposing lithium iron phosphate (LFP) packs will
be economically viable in the United States and China for the coming decade. \citet{Zhuang2025technoeconomic} combine module-level ageing models with a new-battery benchmark to decide whether a retired
module should be reused or recycled, and simulate second lives of 1 to 6 years. For frequency containment reserve,
\citet{Janota2020second} find internal rates of return of 8 to 21\% for second-life batteries in the Czech Republic in their
realistic scenario.

However, these approaches leave three questions open. First, the decision models value a pack whose health is known, so they
cannot value the state-of-health data that the Battery Regulation makes available. Second, they set the revenue of storage from
the cost of new batteries or as a fixed input for each application, not from the prices and technical rules of the market where the
battery is installed. In Norway these prices differ between the five bidding zones \citep{ENTSOE2026prices}, while producer
responsibility organisations run the collection of end-of-life batteries \citep{Thorne2026endoflife}, so packs collected by the same
organisations can earn different revenue depending on the zone where they are installed. Since 2021, day-ahead prices in the southern Norwegian and Swedish
zones have moved with those of Germany and Luxembourg, while prices in the northern zones have not moved with them \citep{Phan2026Divergence}.
From late 2020 to October 2024, the price of the south-western zone NO2 was higher than that of the northern zone NO4 in almost every hour
\citep{Phan2026margins}. Such zonal price differences have also been used to study the choice between green and conventional bonds
of issuers on Oslo B{\o}rs \citep{Phan2026green}, but not to value used batteries. Finally, the policy instruments that act on the choice, namely the recovery targets, access to
state-of-health data and the rules of the reserve markets, have not been compared within one decision or against the price of new
batteries.

To address these issues, we develop a routing model, which sends each used pack to reuse or recycling. It compares the reuse
and recycling value of a pack for each state of health, chemistry and bidding zone, with revenue from day-ahead arbitrage and from
frequency containment reserve for normal operation (FCR-N). The model yields the required revenue, which is the lowest annual
revenue at which reuse beats recycling, the second-life length needed for reuse to beat recycling, the share of end-of-life packs
for which it does so, the bid that competition from new packs allows and the value of a state-of-health test. We apply it to the five Norwegian bidding zones (NO1 to
NO5) and use it to compare three policy levers, the reserve rules, the recovery targets and access to state-of-health data, against
one market condition, the price of new packs. With the conservative second life of \parYearsRef{} years, the shortest length studied, day-ahead
arbitrage does not make reuse beat the value of the recovered metals in any zone. FCR-N revenue makes reuse beat recycling for the
\resSharelfp\% of end-of-life LFP packs above a state of health of \resBelfp{}, when only the costs of the battery
itself are counted, the revenue assumptions favour reuse and the state of health of each pack is known. A state-of-health test is then worth \resTestlfp{} euros (EUR) per LFP pack. When the repurposed pack is
priced against a new stationary pack at the \ncYear{} price, reuse beats recycling only for LFP packs above a state of health of
\ncMainBelfp{}, and the test is worth nothing.

\section{Policy and market setting}
\label{sec:setting}

Three sets of rules frame the choice between reuse and recycling of a Norwegian electric vehicle battery. The Battery
Regulation sets minimum shares of lithium, cobalt and nickel that recyclers must recover, \parRecLiPct\% for lithium and
\parRecCoPct\% for cobalt and nickel from the end of 2027 and 80\% and 95\% from the end of 2031 \citep{EU2023battery}. From
18 August 2024 the battery management system must hold the state-of-health data. The battery passport applies only to batteries placed on the market from 18 February 2027, so the packs that reach the end
of their first life in the coming years carry no passport \citep{EU2023battery}. A firm that repurposes a battery places it on the market anew and counts as its manufacturer under
the Regulation \citep{EU2023battery}. In Norway, dismantlers sell many end-of-life batteries for further use,
and treatment centres recycle the packs that are neither sold nor stockpiled, most of them recalled packs \citep{Thorne2026endoflife}. A firm that buys a used pack for storage must then sell its services in the
electricity market.

A stationary battery in Norway can earn revenue in two ways that this study compares. It can buy electricity in low-price hours
and sell it in high-price hours of the day-ahead market, where each of the five bidding zones has its own price \citep{ENTSOE2026prices}.
It can also hold capacity for the transmission system operator in the reserve markets. In the auction data used here, the
FCR-N capacity price is the same in all five zones in almost every hour
\citep{Statnett2026reserves}. The Nordic technical requirements treat a battery as a limited energy reservoir
when it cannot sustain full activation for two hours, and such a unit must keep part of its power for the management of its
charge \citep{ENTSOE2025technical}. These requirements therefore set how much reserve capacity a battery of a given size can
sell.
Batteries have entered the Nordic reserve markets mainly in Sweden and Finland. On 1 January 2025, 297 MW of batteries were
prequalified for FCR-N in Sweden, 106 MW in Finland and 0.4 MW in Norway \citep{NordicTSOs2025batteries}. In Sweden, the
capacity prices of the reserve markets have fallen since 2022 as supply grew, with batteries among the new suppliers
\citep{SvK2026balancing}.

\section{Methods}

\subsection{Overview}

\begin{figure}[p]
  \centering
  \includegraphics[scale=0.875]{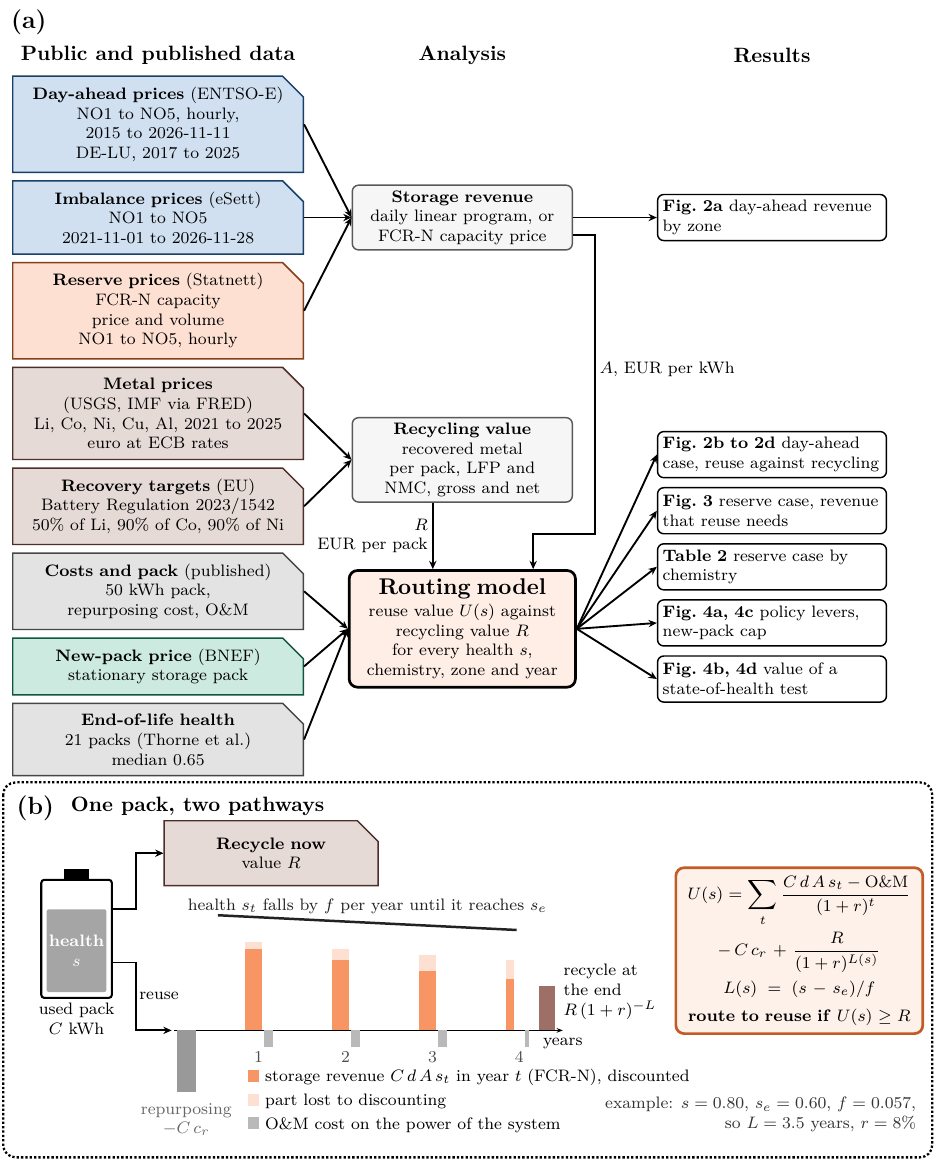}
  \small
  \caption{Overview of the study. (a) Data (left), coloured by kind, the analysis steps (middle) and the results (right).
  (b) The two pathways of one pack, with recycling value $R$, storage revenue $A$ and state of health $s$. Recycling returns
  $R$ at once. Reuse costs the repurposing cost at the start, earns storage revenue minus operation and maintenance (O\&M) cost in
  each year while the state of health falls, and returns $R$ when the second life ends. The bars, of illustrative height, show an
  example pack with a state of health of \parStartSohRef{} that sells FCR-N capacity (orange, the main case). Gross and net recycling value are before and
  after mechanical processing cost. ENTSO-E, European Network of Transmission System Operators for Electricity. FCR-N, frequency
  containment reserve for normal operation. DE-LU, Germany and Luxembourg. USGS, United States Geological Survey. FRED, Federal Reserve Economic Data. ECB,
  European Central Bank. IMF, International Monetary Fund. EU, European Union. EUR, euro. BNEF, BloombergNEF. Li, lithium. Co, cobalt. Ni, nickel. Cu, copper. Al, aluminium. LFP, lithium iron phosphate. NMC, nickel
  manganese cobalt. In every figure, blue marks electricity prices and day-ahead revenue, with one shade per
  bidding zone from dark in the south to light in the north (NO2, NO1, NO5, NO3 and NO4). Orange marks the main result and FCR-N
  reserve revenue, brown recycling value and metals, teal new packs, and grey costs, reference lines, ranges and context. Black marks the required revenue and the value of
  perfect data. In the
  data figures, LFP and NMC packs differ by line style and marker fill, not by colour.}
  \label{fig:overview}
\end{figure}

An overview of the study is presented in Figure~\ref{fig:overview}. Hourly day-ahead prices for the five Norwegian bidding
zones yield the revenue of a battery that buys and sells electricity each day, and hourly FCR-N capacity prices yield the
revenue of a battery that holds capacity for the transmission system operator. Imbalance prices for the same zones check the
day-ahead revenue without foresight, and day-ahead prices for Germany and Luxembourg give a benchmark outside Norway. Prices of lithium, cobalt, nickel,
copper and aluminium, combined with the recovery targets of the Battery Regulation, determine the value of recycling the same
pack, and the price of new stationary storage packs bounds what a buyer would pay for a used one. A routing model
then compares reuse and recycling for each state of health, when the health of end-of-life packs varies as in 21 packs of
one vehicle model reported for Norway \citep{Thorne2026endoflife}, and prices the value of a state-of-health test and the
bid that competition from new packs allows. All data are public or published, and Supplementary Table~S1 and Section~S1.1
list each source with its coverage and resolution. All steps run as scripts in Python 3.13 with NumPy 2.5.5, pandas 3.1.2,
SciPy 1.18.1 and matplotlib 3.11.2, and the HiGHS solver 1.12.0 of SciPy solves the linear programs.

\subsection{Storage revenue}

This step computes the storage revenue $A$, the annual revenue of a battery per kWh of usable capacity before second-life
degradation, for the two revenue sources. Day-ahead arbitrage can be computed for every zone and day from public prices, so it makes the
zones comparable \citep{ENTSOE2026prices}. For each zone and local day, a linear program chooses the hourly charge and
discharge of a battery with 1 MWh of usable energy and \parPower{} MW of power. The battery starts each day empty, discharges
at most one full cycle per day, and has an efficiency equal to the square root of the 85\% round-trip efficiency on charge and
again on discharge. The
two-hour size, the round-trip efficiency and the one-cycle limit are assumptions of this study. The program knows the prices of the whole day in advance
and ignores grid tariffs, fees and forecast errors, so its revenue is an upper bound. Two checks without this foresight are
reported in Supplementary Tables~S2 and S7. In the first, the battery repeats the schedule that was optimal on the previous day. In
the second, the program and this rule run on the single imbalance prices of each zone \citep{eSett2026prices}, which settle the
deviations from the day-ahead plan. The annual value is the mean daily revenue times 365, for the full years 2015 to 2025. The
\mapPartialYear{} prices end on 11 November. In the full years \biasFirstYear{} to \biasLastYear{}, the revenue from 1 January to
11 November, annualised, is on average \biasMean{} times the full-year value, with a range of \biasMin{} to \biasMax{} across zones and years, so the
partial year is left out of the results. Averaging the prices to the hour also leaves out part of the revenue. On the \nativeDays{} days from 1 October 2025 to 11 November 2026, when day-ahead prices were set per
quarter hour,
the revenue at the native resolution was \nativeGainSouth{} higher in NO1 and NO2 and \nativeGainNorth{} higher in NO3 and NO4. Only the last quarter of
\beYear{} was set per quarter hour, so the \beYear{} revenue is slightly understated.

The reserve case, which was not fixed in advance, takes FCR-N as the reserve product, because its price is nearly the same in every zone
\citep{Statnett2026reserves}. A battery with \parPower{} MW per MWh of usable energy holds one hour of full activation in each
direction from half charge, so it counts as a limited energy reservoir. Such a unit must sustain full FCR-N activation for at
least 60 minutes in each direction, should start a period near half charge and must have power of \parPowerReservation{} times
its FCR-N capacity, because \parReservationPct\% of the capacity is kept for energy management \citep{ENTSOE2025technical}. The battery can
therefore sell $P/k$ = \parFcrOffered{} MW of FCR-N per MWh, where $P$ is its power per MWh and $k$ = \parPowerReservation{}. It
sells this capacity in each hour $h$ in which FCR-N was bought, so its revenue per kWh of usable capacity and year is
\begin{equation}
  A = \frac{P}{k}\, \frac{H\, \tilde{p}}{1000},
  \label{eq:fcr}
\end{equation}
where $H$ is the number of such hours in the year and $\tilde{p}$ the median of their capacity prices in EUR per MW and hour.
The median keeps a few hours of extreme prices from carrying the result. It lies below the mean, which yields \rsensMeanRevenue{}
EUR per kWh and year in \resYear{}. The requirements foresee an energy rule of up to \parEnergyHours{} hours per direction
\citep{ENTSOE2025technical}, which would cap the capacity at \parFcrOfferedEnergyRule{} MW per MWh. Both this rule and the sale
of the full \parPower{} MW, which the requirements do not allow, are reported as sensitivities. The revenue assumes that the
battery is accepted in every such hour at the clearing price and is never unavailable, and it ignores the energy that the
symmetric product moves, prequalification and the effect of the battery on the price. The market size is the median hourly
volume bought, summed over the zones. It is also given as the number of packs whose FCR-N capacity would fill it, for packs of
\parUsableKwh{} kWh of usable capacity, which is a \parPackKwh{} kWh pack at a state of health of \parStartSohRef{} and a depth of discharge of
\parDod{}.

\subsection{Recycling value}
\label{sec:recycling}

This step computes the recycling value $R$ of a pack, the value of the lithium, cobalt and nickel recovered from it, at the recovery targets
for 31 December 2027 \citep{EU2023battery}. The metal contents of a \parPackKwh{} kWh pack, \parNmcLi{} kg of lithium,
\parNmcCo{} kg of cobalt and \parNmcNi{} kg of nickel for a nickel manganese cobalt (NMC) pack and \parLfpLi{} kg of lithium for
an LFP pack, are taken from \citet{Nishihara2026assessing}, who cites \citet{Stephens2025perspective}. They equal the metal in the
positive active material of NMC622 and LFP cells in the bill of materials of \citet{Stephens2025perspective}. Lithium is priced
as the annual average of battery-grade lithium carbonate, in real United States dollars (USD) as reported, cobalt as the annual
average United States spot cathode price, where the 2025 values are estimates \citep{USGS2026mcs}, and nickel as the annual mean
of the monthly prices of the International Monetary Fund, retrieved from Federal Reserve Economic Data (FRED)
\citep{FRED2026nickel}. Prices are converted to euro at the annual average rate of the same year
\citep{ECB2026exr}. This gross value is an upper bound on what a recycler pays. Recyclers pay for black mass, the shredded electrode material from
which the metals are recovered, only a share of the metal value, about 65 to 70\% for nickel and cobalt black mass in the United States in 2024, and they price LFP black mass on its
lithium content alone \citep{IEA2024recycling}. LFP recycling may even need a gate fee paid to the recycler when lithium prices
are low \citep{IEA2025outlook}. A net value subtracts the operating cost of mechanical recycling, about \parMechCost{} EUR per kg
of battery material \citep{SoldanCattani2025economic}, applied to the whole pack mass from a pack-level specific energy of
\parLfpWhKg{} Wh per kg for LFP and \parNmcWhKg{} Wh per kg for NMC \citep{Xu2020future}. The NMC specific energy is that of NMC111,
the lowest of the NMC values in that study, so it yields the largest pack mass. The processing cost is then \processingCostlfp{} EUR
per LFP pack and \processingCostnmc{} EUR per NMC pack, a lower bound because hydrometallurgical treatment is not included. One
sensitivity uses the recovery targets for 31 December 2031. Another adds the positive and negative current collector foils, with
the masses per cell in the bill of materials of \citet{Stephens2025perspective} scaled to the pack by its number of cells. The
positive foil is taken as aluminium and the negative foil as copper, as in the usual cell design. This yields \parLfpCu{} kg of
copper and \parLfpAl{} kg of aluminium per LFP pack and \parNmcCu{} kg and \parNmcAl{} kg per NMC pack. Both metals are recovered at the copper target, because the Regulation sets no target for aluminium \citep{EU2023battery},
and they are priced as the annual mean of the monthly prices of the International Monetary Fund, retrieved from FRED
\citep{FRED2026aluminium, FRED2026copper}.

\subsection{Routing model}
\label{sec:routing}

The routing model compares the two pathways for each pack. For a pack of nominal capacity $C$ and true state of health $s$, the
reuse value is
\begin{equation}
  \begin{split}
  U(s) &= C\,d\,A \sum_{t} \frac{w_t\, s_t}{(1 + r)^{t}} - C\,d\,s\,P\,o \sum_{t} \frac{w_t}{(1 + r)^{t}}
  - C\, c_r + \frac{R}{(1 + r)^{L(s)}},\\
  L(s) &= \max\!\left(0, \frac{s - s_e}{f}\right),
  \end{split}
  \label{eq:reuse}
\end{equation}
with the parameters of Table~\ref{tab:parameters}. The first term is the storage revenue, earned on the usable capacity
$C\,d\,s_t$ while the state of health falls by $f$ per year from $s$ to the end of the second life at $s_e$. Year $t$ carries
the weight $w_t = \min(1, \max(0, L(s) - t + 1))$, which is below one only in a partial last year, and the state of health
$s_t = s - f\,(t - 1 + w_t/2)$ in the middle of the part of the year that is used. The second term is the fixed operation and
maintenance (O\&M) cost on the power of the system, $P$ kW per kWh of usable capacity at the start of the second life, which is
held fixed while the capacity falls. The third term is the repurposing cost per kWh of nominal capacity, and the last term is
the recycling value of the same pack, received when the second life ends. Revenue and costs are booked at the end of each year, and the
revenue and metal prices of one year are held for the whole second life. A pack below $s_e$ is recycled at once. We call this
setting battery-only costs, because it charges the repurposing cost and O\&M but not the other equipment of a storage system.
In a full-system variant, the other costs of a new storage system are charged as well, \parSys{} EUR per kWh of remaining
capacity, which is the sum of the cost items per kWh other than the battery in \citet{Lieskoski2024techno}. The break-even state
of health is the lowest $s$ at which $U(s) \geq R$, and reuse beats recycling for every pack above it.

Two further quantities summarise the routing model. The required revenue is the lowest storage revenue $A$ at which
$U(s) \geq R$, for each chemistry and state of health. It does not depend on the zone, so the revenue of any market can be placed
against it. The second-life length is the number of years in which a pack falls from a state of health of \parStartSohRef{} to
\parEndSoh{} at the fade rate $f$, so a pack that starts with a lower state of health serves for a shorter time at the same fade
rate. The second-life length needed is the lowest such length, on a grid from 1 to \minYearsHigh{} years in steps of 0.1 year,
at which $U(s) \geq R$ for each revenue source, zone, chemistry and state of health.

The central second-life length of \parYearsRef{} years is the one modelled by \citet{Lieskoski2024techno} for peak shaving with
one cycle a day. We call it the conservative second life, because it is the shortest length studied here and so works against
reuse. Laboratory cells whose ageing shows a knee, the point after which capacity falls faster, reach that point at or before a
state of health of 0.80 in all but one of 17 datasets \citep{Attia2022knees}. A pack that starts its second life near this state
of health may therefore fade faster than its first life suggests. Most retired first-generation Nissan Leaf packs keep a state of
health of 0.60 to 0.67, and at one cycle a day two cells from one such pack would take about 12 years to fall to 0.50
\citep{Gao2024evaluation}. This fade is slower than the slowest rate used here, which corresponds to a second-life length of
\minRangeHigh{} years. Both sources report results for cells, not packs, so the analyses cover second-life lengths from
\minRangeLow{} to \minRangeHigh{} years and report the second-life length needed for reuse to beat recycling. The second
life also depends on the duty. In one ageing model, packs that start at a state of health of 0.80 reach 0.60 after 4.7 years in
area regulation, after 5.9 years in self-consumption and after 15 years in support of fast electric vehicle charging
\citep{CanalsCasals2019second}. No source gives the
second-life fade of packs by chemistry and for the two duties compared here, so the same fade applies to both chemistries and both
revenue sources.

\subsection{Value of a state-of-health test}

This step values the information in a state-of-health reading. The state of health of end-of-life packs follows a
distribution $\pi(s)$, a normal distribution with mean \parEolMean{} and
standard deviation \parEolSd{}, truncated to 0.40 to 0.95 and evaluated on a grid of step 0.001. It matches the median of 0.65
and the range of 0.48 to 0.81 of 21 Norwegian packs \citep{Thorne2026endoflife}. These packs are all of one vehicle model, the
source does not state their chemistry, and for lack of other Norwegian data the same distribution is applied to LFP and NMC
packs. Without data, every pack goes to the pathway
with the higher expected value, which is worth
\begin{equation}
  V_0 = \max\Big(\sum_s \pi(s)\, U(s),\; R\Big).
  \label{eq:nodata}
\end{equation}
A test returns a reading $y = s + \varepsilon$ with a normal error $\varepsilon$ of standard deviation $\sigma$. A pack goes to reuse
when its expected reuse value given the reading, $\bar U(y) = \sum_s \pi(s\mid y)\, U(s)$ with $\pi(s\mid y) \propto
\phi_\sigma(y - s)\, \pi(s)$, is at least $R$. The expected value per pack with the test is
\begin{equation}
  V_\sigma = \sum_y \sum_s \phi_\sigma(y - s)\, \pi(s)\, \big[\mathbf{1}\{\bar U(y) \geq R\}\, U(s)
  + \mathbf{1}\{\bar U(y) < R\}\, R\big],
  \label{eq:test}
\end{equation}
where $\phi_\sigma$ is the normal density of the error, normalised over the readings on the grid. The value of a test is
$V_\sigma - V_0$ and the value of perfect data $\sum_s \pi(s) \max(U(s), R) - V_0$. Both are averages over all end-of-life
packs and gross of the cost of the test. In a sensitivity the baseline is the state of health reported by the battery management system (BMS),
with error $\sigma_b$ = \parBmsSd{}, and the test is worth $V_\sigma - V_{\sigma_b}$. The BMS-reported state of health is assumed to be readable at almost
no cost, but the reported number comes from undisclosed calculations and can be inaccurate, as a study of home storage systems reports
\citep{Figgener2024multi}. In a study of 1,114 vehicles in South Korea, the BMS-reported state of health failed to track capacity
estimated from charging data, with rank correlations from 0.10, which was not significant, to 0.62 under restrictive filtering, and
384 vehicles reported no state of health \citep{Park2026battery}. The error $\sigma_b$ is
therefore an assumption. In laboratory LFP cells of one type, the cycle count does not reveal the state of health when the
charging history differs (Supplementary Figure~S1 and Section~S1.2), which suggests that the use history alone is a weak guide to
the health of a pack.

\subsection{Competition from new packs}
\label{sec:newpacks}

A repurposer sells its packs to storage owners who can also buy new packs. \citet{Neubauer2015identifying} cap the price of a
repurposed pack at the price of a new pack times a health factor, and \citet{Lieskoski2024techno} add a discount for a used
product. A repurposed pack then sells at
\begin{equation}
  p_u(s) = K_U\, K_H(s)\, C_N
  \label{eq:resale}
\end{equation}
per kWh of nominal capacity, where $C_N$ is the price of a new pack, $K_U$ = \parUsedDiscount{} the discount that buyers apply
to a used product and $K_H(s)$ the health factor. The health factor is the present value of the capacity that the used pack
delivers over its second life, $\sum_t w_t s_t (1+r)^{-t}$, divided by that of a new pack that starts at a state of health of 1.0
in the same duty. Both packs are assumed to fade at the same rate to the same end of life. This assumption favours the used pack if new
stationary cells last longer. The depth of discharge applies to both packs alike, so it cancels in the health factor. The
repurposer can then bid $C\,(p_u(s) - c_r)$ for a used pack, and reuse beats recycling only where this bid is at least $R$. We
call this bid the new-pack cap, because under it the reuse value is the lower of $U(s)$ and the bid. The new-pack price $C_N$ is the average
price of a new stationary storage pack in 2025, \parNewPackUsd{} USD per kWh \citep{BNEF2025lithium},
converted at the annual exchange rate. The rack price of stationary storage batteries rose by 23\% in 2026
\citep{BNEF2026battery}, but it is a different series from this pack price, so the rise is not applied. Five sensitivities
change one setting each. The first uses the 2024 price of \parNewPackPrevUsd{} USD per kWh, implied by the reported fall of
\parNewPackFallPct\% to 2025. The second uses the average price of all new packs in 2025, \parNewPackAllUsd{} USD per kWh
\citep{BNEF2025lithium}. The others remove the used-product discount, use the low repurposing cost and assume a
ten-year life for both packs.

\begin{table}[!t]
  \centering
  \small
  \caption{Parameters of the routing model. Range, values used in the sensitivity analyses. Gross and net recycling value
  are before and after mechanical processing cost. EUR, euro. FCR-N, frequency containment reserve for normal operation.
  O\&M, operation and maintenance. sd, standard deviation. USD, United States dollar. BMS, battery management system.
  The slow end of the fade and the long end of the second life are set below the 12 years of \citet{Gao2024evaluation}. Other
  system costs sum the cost items per kWh of \citet{Lieskoski2024techno}. The end-of-life mean and sd are fitted to the median
  and range of \citet{Thorne2026endoflife}.}
  \label{tab:parameters}
  \footnotesize
  \setlength{\tabcolsep}{4pt}
  \begin{tabular}{l>{\raggedright\arraybackslash}p{4.6cm}ll>{\raggedright\arraybackslash}p{3.6cm}}
    \toprule
    symbol & parameter & value & range & source \\
    \midrule
    $C$ & nominal pack capacity (kWh) & \parPackKwh & & \citet{Nishihara2026assessing} \\
    $d$ & depth of discharge & \parDod & \parDodLow{} to \parDodHigh & \citet{Lieskoski2024techno}, assumed \\
    $s_e$ & state of health at end of second life & \parEndSoh & \parEndSohLow & \citet{Lieskoski2024techno} \\
    $f$ & fade per year in second life & \parFade & \mcFadeLow{} to \mcFadeHigh & \citet{Lieskoski2024techno, Gao2024evaluation} \\
    & second-life length, \parStartSohRef{} to \parEndSoh{} (years) & \parYearsRef & \minRangeLow{} to \minRangeHigh & \citet{Lieskoski2024techno, Gao2024evaluation} \\
    $r$ & discount rate (\%) & \parRatePct & \parRateLowPct{} to \parRateHighPct & \citet{Lieskoski2024techno}, assumed \\
    $o$ & fixed O\&M (EUR per kW and year) & \parOm & \mcOmLow{} to \mcOmHigh & \citet{Lieskoski2024techno}, assumed \\
    $P$ & power per kWh of usable capacity (kW) & \parPower & \parPowerLow & this study \\
    $k$ & power required per MW of FCR-N capacity & \parPowerReservation & 1 & \citet{ENTSOE2025technical} \\
    & FCR-N energy per direction (hours) & 1 & \parEnergyHours & \citet{ENTSOE2025technical} \\
    $c_r$ & repurposing cost (EUR per nominal kWh) & \parRep & \parRepLow{} to \parRepHigh & \citet{Lieskoski2024techno} \\
    & other system costs, full-system variant (EUR per kWh) & \parSys & & \citet{Lieskoski2024techno} \\
    & FCR-N revenue, fall per year (\%) & 0 & \parDeclineLowPct{} to \parDeclineHighPct & assumption \\
    & FCR-N availability (\% of hours) & 100 & \parAvailabilityPct & assumption \\
    $C_N$ & new stationary pack (USD per kWh) & \parNewPackUsd & \parNewPackAllUsd{} to \parNewPackPrevUsd & \citet{BNEF2025lithium} \\
    $K_U$ & used-product discount & \parUsedDiscount & 1 & \citet{Lieskoski2024techno} \\
    & end-of-life state of health, mean & \parEolMean & \parEolMeanLow{} to \parEolMeanHigh & \citet{Thorne2026endoflife} \\
    & end-of-life state of health, sd & \parEolSd & \priorSdLow{} to \priorSdHigh & \citet{Thorne2026endoflife} \\
    $\sigma$ & state-of-health test error (sd) & \parTestSd & \parTestSdLow{} to \parTestSdHigh & assumption \\
    $\sigma_b$ & BMS-reported state of health, error (sd) & & \parBmsSd & assumption \\
    \bottomrule
  \end{tabular}
\end{table}

\subsection{Sensitivity analyses}

None of the sensitivity analyses was fixed in advance. In the reserve case, one setting at a time is changed against the main
model, with the ranges of Table~\ref{tab:parameters}. The settings fall into four groups. The first covers the market and its
rules, the second the battery, the third costs and policy, and the fourth data. Three policy levers enter through four of these
settings. The reserve rules enter as the power rule for limited energy reservoirs and as the longer energy rule. The recovery targets enter as
the 2031 targets. Access to data enters as the BMS-reported state of health, used as the baseline of a test. The price of new
packs is a market condition rather than a policy lever, and it enters through the new-pack cap of
Section~\ref{sec:newpacks}. The transmission system
operators set the reserve rules for system security, not as battery policy, but these rules act on the choice between reuse and
recycling in the same way as the other levers. The day-ahead case has its own checks, a rule
without foresight, one setting changed at a time and a scenario sweep of the uncertain settings (Supplementary Tables~S2, S5
and S6).

\section{Results}

\subsection{Day-ahead arbitrage falls short of recycling}
\label{sec:dayahead}

\begin{figure}[p]
  \centering
  \includegraphics[width=\textwidth]{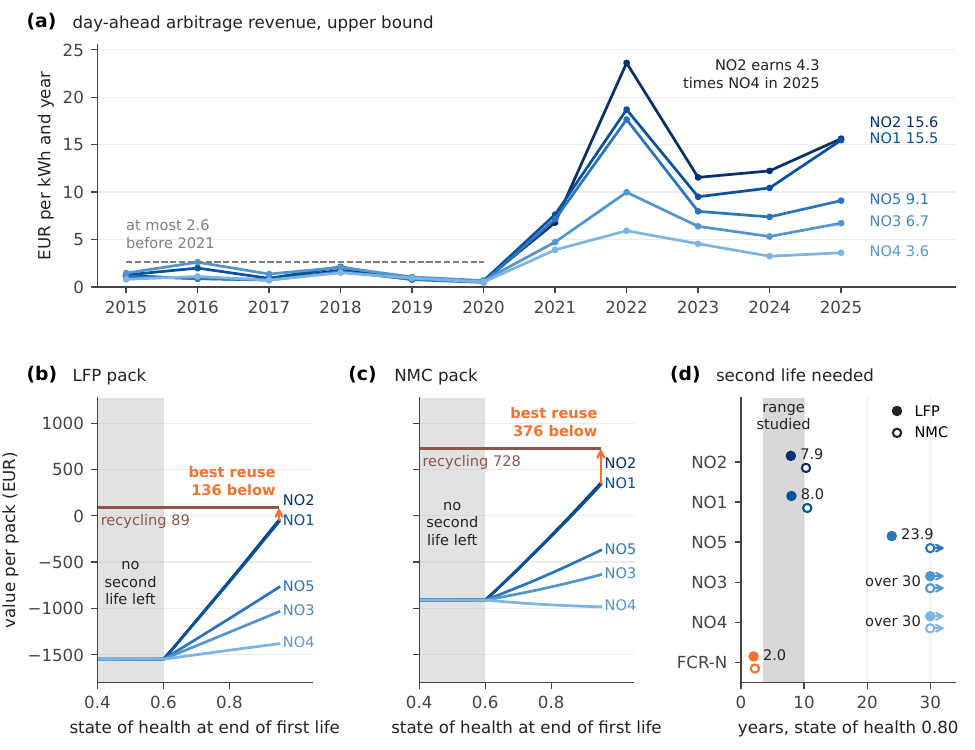}
  \caption{With the conservative second life, day-ahead arbitrage revenue in \beYear{} falls short of what reuse needs to
  beat recycling in every bidding zone. (a) Upper bound on
  day-ahead arbitrage revenue per kWh of usable capacity and year, by bidding zone, before second-life degradation, with
  \parPower{} kW of power per kWh, 85\% round-trip efficiency, one cycle per day and perfect daily foresight. Dashed grey line, the highest value of any
  zone before \daEarlyBefore{}. (b) Value of a \parPackKwh{} kWh lithium iron phosphate (LFP) pack and (c) of a nickel manganese cobalt (NMC)
  pack in \beYear{} when reused with day-ahead arbitrage revenue, by state of health and zone, against its gross recycling value
  (brown line). The orange arrow shows how far the best reuse value lies below the recycling value at the highest state of health shown.
  Grey region, states of health below \parEndSoh{}, where no second life is left, so the reuse value is the recycling value minus
  the repurposing cost. (d) Second-life length needed for reuse to beat recycling for a pack with a state of health of
  \minSoh{}, with day-ahead arbitrage revenue by zone from south to north and, in the bottom row, with revenue from frequency
  containment reserve for normal operation (FCR-N) at the median price. Arrows mark that no length up to \minYearsHigh{} years makes reuse beat recycling. Grey band, the second-life
  lengths studied. Filled circles, LFP. Open circles, NMC. Battery-only costs, repurposing cost \parRep{} EUR per kWh and, in
  (b) and (c), the conservative second life of \parYearsRef{} years. EUR, euro.}
  \label{fig:dayahead}
\end{figure}

Figure~\ref{fig:dayahead}a shows the upper bound on day-ahead arbitrage revenue in each zone. The revenue stays low in every zone
before 2021, rises with the energy crisis and peaks in 2022 at \arbNOtwoYtwentytwo{} EUR per kWh and year in NO2 and
\arbNOfourYtwentytwo{} EUR in NO4. A rule that repeats the previous day's optimal schedule earns \nofRatioAllMin\% to
\nofRatioAllMax\% of this upper bound across zones and years from \nofFirstYear{} to \nofYear{} (Supplementary Table~S2). With
the upper bound and the conservative second life, reuse does not beat recycling in any zone, for either chemistry, at
any state of health up to 0.95 (Figure~\ref{fig:dayahead}b and c). A pack at \parStartSohRef{} reaches \parEndSoh{} after
\parYearsRef{} years, too soon for the arbitrage revenue to recover the repurposing cost of \lostRepurposing{} EUR per pack, and
the highest price that a repurposer can pay is negative for every LFP pack (Supplementary Table~S3). Net of mechanical processing
cost, the recycling value of an LFP pack is \recycleNetlfp{} EUR. Reuse then loses less than recycling for LFP packs above a state of
health of \netBeNOonelfp{} in NO1 and NO2, fewer than 0.5\% of end-of-life packs, but neither pathway is profitable for any LFP pack
in any zone in \beYear{} (Supplementary Figure~S2 and Section~S1.3).

Figure~\ref{fig:dayahead}d reports the converse result, the second-life length needed for reuse to beat recycling, by zone and,
in its bottom row, with FCR-N revenue (Section~\ref{sec:reserve}). An LFP pack with a state of health of \minSoh{} needs \minDaNOonelfp{} years in NO1 and \minDaNOtwolfp{} years in NO2, and an NMC
pack \minDaNOonenmc{} and \minDaNOtwonmc{} years. In NO3 and NO4 no second-life length of up to \minYearsHigh{} years makes reuse
beat recycling, with revenue held at its \beYear{} level, and Supplementary Table~S4 lists the lengths at other states of health.
Within the range of \minRangeLow{} to \minRangeHigh{} years, day-ahead arbitrage therefore makes reuse beat recycling for LFP packs
at \minSoh{} only in NO1 and NO2. Changing one setting at a time and the joint scenario sweep yield a similar picture
(Supplementary Tables~S5 and S6). Across the sweep, which covers second-life lengths from \minRangeLow{} to \minRangeHigh{} years
but none shorter than the main model, reuse beats recycling for a median of \mcShareNOtwolfp\% of LFP packs in NO2, and the 95th
percentile is \mcShareHighMax\%. Imbalance prices would make reuse beat recycling only with foresight. A battery that knows them
in advance earns more than the day-ahead upper bound in \imbKnownAboveDaKnown{}, with a break-even state of health in
\imbYear{} from \imbBeKnownNOfourlfp{} in NO4 to \imbBeKnownNOfivelfp{} in NO5 for LFP packs. A battery that repeats the previous day's
schedule earns less than that bound in \imbRepeatBelowDaKnown{} and makes reuse beat recycling in \imbRepeatReuseZones{}
(Supplementary Table~S7).

\subsection{Reserve revenue suffices for healthier packs}
\label{sec:reserve}
\label{sec:required}

\begin{figure}[!t]
  \centering
  \includegraphics[width=\textwidth]{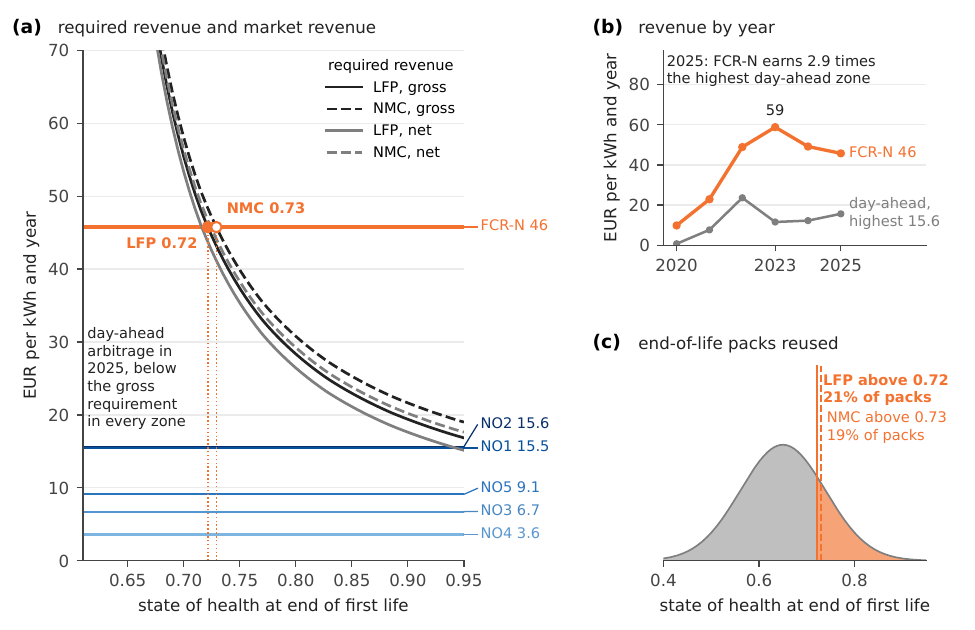}
  \caption{Revenue from frequency containment reserve for normal operation (FCR-N) exceeds the revenue that reuse needs for the
  healthier end-of-life packs, while day-ahead arbitrage reaches the gross requirement in no zone. (a) Required revenue, the lowest annual revenue per
  kWh of usable capacity at which reuse is worth at least as much as recycling, by state of health, for gross recycling value
  (dark lines) and net of mechanical processing cost (grey lines). Blue lines, upper bound on day-ahead arbitrage revenue of each
  bidding zone in \reqYear{}. Orange line, FCR-N revenue at the median hourly price in \reqYear{}, the same in every zone. Orange
  points, the state of health above which FCR-N revenue meets the gross required revenue of each chemistry. (b) FCR-N revenue at
  the median price by year (orange) and the highest day-ahead arbitrage revenue of any zone in each year (grey). (c) Assumed
  state-of-health distribution of end-of-life packs, normal with mean \parEolMean{} and standard deviation \parEolSd{}, with the share above the break-even state of health of each chemistry, which reuse would take
  with perfect data (orange area for LFP). Solid lines and filled points, lithium iron phosphate (LFP). Dashed lines and open
  points, nickel manganese cobalt (NMC). Conservative second life of \parYearsRef{} years, battery-only costs, repurposing cost
  \parRep{} EUR per kWh. EUR, euro.}
  \label{fig:reserve}
\end{figure}

To place any revenue source against the reuse decision, Figure~\ref{fig:reserve}a shows the required revenue by state of health.
At a state of health of \reqSohEighty{}, reuse beats gross recycling value once the pack earns \reqGrosslfpEighty{} EUR per kWh of
usable capacity and year for LFP and \reqGrossnmcEighty{} EUR for NMC, and \reqNetlfpEighty{} and \reqNetnmcEighty{} EUR net of
mechanical processing cost. At \reqSohNinetyFive{} the required revenue falls to \reqGrosslfpNinetyFive{} and
\reqGrossnmcNinetyFive{} EUR. The two chemistries need similar revenue,
although the metals of an NMC pack are worth \rsensMetalRatio{} times as much as those of an LFP pack. Reuse does not forgo the
recycling value but receives it later, so the recycling value enters the decision only through the discounting over the
second life. Outside Norway, the upper bound on day-ahead arbitrage revenue in Germany and Luxembourg (DE-LU) was
\reqBenchRevenue{} EUR per kWh and year in \reqYear{} \citep{ENTSOE2026prices}, above the required revenue from a state of health
of \reqBenchBelfp{} for LFP and \reqBenchBenmc{} for NMC packs.

When a second-life pack sells FCR-N capacity instead of trading on the day-ahead market, reuse beats recycling for part of the
packs at battery-only costs (Table~\ref{tab:reserve}). At the median hourly capacity price, FCR-N paid \resRevenue{} EUR per kWh
of usable capacity in \resYear{}, \resRatio{} times the highest day-ahead arbitrage revenue of that year (\resDayAheadMax{} EUR in
\resDayAheadMaxZone{}), down from \resRevenuePeak{} EUR in \resRevenuePeakYear{} (Figure~\ref{fig:reserve}b). With gross
recycling value, reuse beats recycling from a state of health of \resBelfp{} for an LFP pack and \resBenmc{} for an NMC pack, so
that with perfect data \resSharelfp\% and \resSharenmc\% of end-of-life packs would be reused (Figure~\ref{fig:reserve}c). The
break-even state of health is nearly the same net of processing cost, and the share of reused packs rises slightly
(Table~\ref{tab:reserve}), because a pack near break-even has a short second life, so reuse
delays the recycling value only briefly and the discounting changes it little. An LFP pack at \minSoh{} needs a second-life length
of \minReslfp{} years (Figure~\ref{fig:dayahead}d), so reuse beats recycling for this pack over the whole range studied, while a pack at
\minResLowSoh{} needs a second-life length of \minResLowlfp{} years, longer than the conservative
\minRangeLow{} years (Supplementary Table~S4). In the full-system variant, reuse beats recycling in none of the
\resFullSystemTotal{} cases of chemistry and processing cost. The FCR-N market bought a median of \resVolumeMw{} MW in
\resYear{}, which the FCR-N capacity of about \resPacksToFill{} packs would fill.

\begin{table}[t]
  \centering
  \caption{Routing results in \resYear{} when a second-life pack sells capacity for frequency containment reserve for normal
  operation (FCR-N) at the median hourly price of \resRevenue{} EUR per kWh of usable capacity and year, by chemistry, with gross
  recycling value and net of mechanical processing cost (net). Break-even health, lowest state of health at which reuse beats
  recycling. Packs reused, share of end-of-life packs above it. Data, value per pack, averaged over all end-of-life packs, of a
  state-of-health test with error \parTestSd{} and of perfect data. The FCR-N price is taken as national, so the
  values hold in every bidding zone. Conservative second life of \parYearsRef{} years, battery-only costs, repurposing cost
  \parRep{} EUR per kWh. EUR, euro. LFP, lithium iron phosphate. NMC, nickel manganese cobalt.}
  \label{tab:reserve}
  \small
\begin{tabular}{llrrrrr}
\toprule
 & & recycling & break-even & packs & \multicolumn{2}{c}{data (EUR)} \\
\cmidrule(lr){6-7}
chemistry & scenario & value (EUR) & health & reused (\%) & test & perfect \\
\midrule
NMC & gross & 728 & 0.73 & 19 & 104 & 119 \\
NMC & net & 322 & 0.73 & 20 & 119 & 136 \\
LFP & gross & 89 & 0.72 & 21 & 128 & 146 \\
LFP & net & $-$415 & 0.72 & 23 & 149 & 169 \\
\bottomrule
\end{tabular}

\end{table}

\subsection{Market rules and new-pack prices outweigh recycling settings}
\label{sec:sensitivity}
\label{sec:newpacksresults}

\begin{figure}[p]
  \centering
  \includegraphics[width=\textwidth]{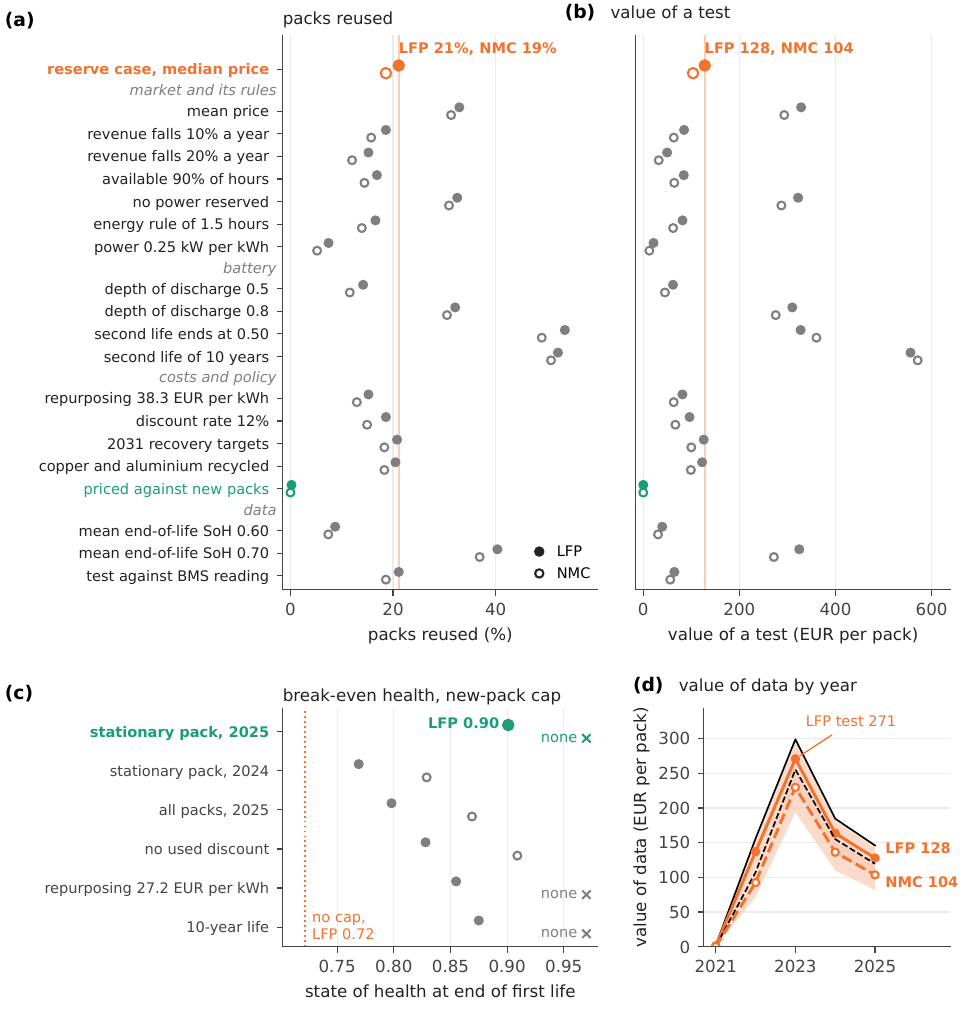}
  \caption{Market rules, the price of new packs and the length of the second life move the share of reused packs and the value of a
  state-of-health test more than the recycling settings. (a) Share of end-of-life packs for which reuse beats recycling with perfect data in the reserve case
  in \rsensYear{} when one setting changes at a time. The top row, in orange with its values, is the reserve case at the median
  price of frequency containment reserve for normal operation (FCR-N). Grey rows change one setting each, in four groups, and the
  teal row prices the repurposed pack against a new stationary pack. (b) Value of a state-of-health test
  with error \parTestSd{} per pack, averaged over all end-of-life packs, for the settings of (a). In its last row the test is
  valued against the state of health reported by the battery management system (BMS) with error \parBmsSd{}. (c) Break-even
  state of health under the new-pack cap in \ncYear{}, the lowest state of health at which the bid for a pack is at least its
  gross recycling value, by setting, with the main setting of \parNewPackUsd{} USD per kWh in teal. Crosses mark that no state
  of health up to \levSohMax{} breaks even. Dotted orange line, the break-even state of health of an LFP pack in the reserve case without
  the cap. (d) Value of a test
  (orange) and of perfect data (black) per pack in the reserve case from \vodFirstYear{} to \vodYear{}. Orange band, test errors
  from \vodTestSdLow{} to \vodTestSdHigh{}. Filled circles and solid lines, lithium iron phosphate (LFP). Open circles and
  dashed lines, nickel manganese cobalt (NMC). Gross recycling value, battery-only costs, conservative second life of
  \parYearsRef{} years and repurposing cost \parRep{} EUR per kWh unless changed. EUR, euro. SoH, state of health. USD, United
  States dollar.}
  \label{fig:levers}
\end{figure}

To find which settings decide the reserve case, Figure~\ref{fig:levers}a changes one setting at a time, and Supplementary
Table~S8 lists the values. The market rules and the revenue move the result more than the recycling settings, including the
recovery targets. Among the market rules, the power rule for limited energy reservoirs moves the result most. Selling the full
\parPower{} MW as FCR-N, which the requirements do not allow, would yield \rsensNoReserveRevenue{} EUR, a break-even state of health
of \rsensNoReserveBelfp{} and reuse for \rsensNoReserveSharelfp\% of LFP packs, against \resSharelfp\% under the rule. An energy
rule of \parEnergyHours{} hours per direction would lower the revenue to \rsensEnergyRuleRevenue{} EUR and the share to
\rsensEnergyRuleSharelfp\%. The FCR-N revenue could fall by \rsensHeadroomPct\% before an LFP pack at \reqSohEighty{} no longer
beats recycling, and a revenue that falls by \parDeclineLowPct\% or \parDeclineHighPct\% a year over the second life lowers the
share of reused LFP packs to \rsensDeclineLowSharelfp\% and \rsensDeclineHighSharelfp\%.

Battery settings move the result in both directions, and the second-life length moves it more than any reserve rule
(Figure~\ref{fig:levers}a). A second life of \minRangeHigh{} years raises the
share of reused LFP packs to \rsensLifeTenSharelfp\%, against \rsensNoReserveSharelfp\% without the power rule and
\rsensEnergyRuleSharelfp\% under the energy rule. A battery with \parPowerLow{} kW
per kWh holds two hours of full activation from half charge, so it is not a limited energy reservoir and needs no power
reservation, but it sells less capacity per kWh and the share falls to \rsensPowerLowSharelfp\%. The recovery targets for 2031 raise the recycling value, but the required revenue at \reqSohEighty{} rises
only by \rsensRecoveryDeltalfp{} EUR for an LFP pack and \rsensRecoveryDeltanmc{} EUR for an NMC pack, to
\rsensRecoveryRequiredlfp{} and \rsensRecoveryRequirednmc{} EUR, and the share of reused LFP packs stays at
\rsensRecoverySharelfp\%. Counting the copper and aluminium of the current collectors raises the recycling value of an LFP pack to
\rsensCopperAlRecyclelfp{} EUR and lowers the share of reused LFP packs to \rsensCopperAlSharelfp\%.

When a repurposed pack must compete with a new stationary pack, its resale price caps what a repurposer can bid for it
(Figure~\ref{fig:levers}c and Supplementary Table~S9). At the \ncYear{} price of \parNewPackUsd{} USD per kWh, or
\ncMainNewEur{} EUR, a pack at a state of health of \reqSohEighty{} has a health factor of \ncMainKh{} and resells for
\ncMainResale{} EUR per kWh, which leaves \ncMainBid{} EUR per kWh after the repurposing cost. Reuse then beats recycling only from
a state of health of \ncMainBelfp{} for an LFP pack and for no NMC pack up to 0.95, whatever the market revenue. A pack at
\reqSohEighty{} would need a new-pack price of \ncMainNeedlfp{} USD per kWh if it is an LFP pack and \ncMainNeednmc{} USD if it is
an NMC pack. At the 2024 price of \parNewPackPrevUsd{} USD and at the average price of all new packs, \parNewPackAllUsd{} USD, the
break-even state of health of an LFP pack is \ncPrevBelfp{} and \ncAllBelfp{}. In the reserve case, the new-pack cap leaves almost no LFP pack in reuse, \rsensNewCellsSharelfp\%
after rounding (Figure~\ref{fig:levers}a).

\subsection{Testing is valuable near break-even}
\label{sec:testing}

Figure~\ref{fig:levers}b shows the value of a state-of-health test per pack in the reserve case at battery-only costs. Without data
every pack is recycled, because the expected reuse value of a pack of unknown health lies below its recycling value. A pack that is
reused although recycling is worth more loses \resLossRatioMin{} to \resLossRatioMax{} times as much as a pack that is recycled
although reuse is worth more (Supplementary Table~S10). A test sends the packs above the break-even state of health to reuse. With a
test error of \parTestSd{}, a test is worth \resTestlfp{} EUR per LFP pack and \resTestnmc{} EUR per NMC pack in \resYear{},
averaged over all end-of-life packs, and perfect data \resPerfectlfp{} and \resPerfectnmc{} EUR. Against the BMS-reported state of
health with error \parBmsSd{}, the test adds \rsensBmsTestlfp{} EUR per LFP pack, so access to the BMS reading is itself worth
\rsensBmsAccesslfp{} EUR per LFP pack when the reading has this error.

The value of a test follows the FCR-N price and the metal prices of each year, from \vodMinlfp{} EUR per LFP pack in
\vodMinYearlfp{} to \vodMaxlfp{} EUR in \vodMaxYearlfp{} (Figure~\ref{fig:levers}d). It depends on how many packs lie near the
break-even state of health. When the mean state of health of end-of-life packs is \parEolMeanLow{} or \parEolMeanHigh{} instead of
\parEolMean{}, the test is worth \rsensPriorLowTestlfp{} or \rsensPriorHighTestlfp{} EUR per LFP pack (Figure~\ref{fig:levers}b),
and across the wider grid of Supplementary Table~S11 and Section~S1.4 it is worth \priorVodLfpMin{} to \priorVodLfpMax{} EUR. The
test is worth nothing in two cases, with day-ahead arbitrage and the conservative second life, where reuse beats recycling for no
pack, and under the new-pack cap. These values are gross of the cost of the test, so a test is worthwhile where it costs less than
this per pack. In repurposing facilities, technician labour is a major cost element \citep{Neubauer2015identifying}, so the cost of
a test depends on how much hands-on work it needs.

\FloatBarrier
\section{Discussion}

Reuse beats recycling only where two conditions hold. A market must yield more than the required revenue
(Section~\ref{sec:required}), and the price of new packs must leave a bid, the resale price minus the repurposing cost, of at least the
recycling value. In Norway in
\beYear{}, FCR-N at battery-only costs meets the first condition for the healthier packs and day-ahead arbitrage meets it for
none, while the second condition holds only for the healthiest LFP packs. The reserve rules decide how much capacity a pack can
sell, and so how many packs meet the first condition. A state-of-health test is worth most where the break-even state of health lies inside the spread of incoming
packs, which is the case for FCR-N at battery-only costs and not for day-ahead arbitrage or under the new-pack cap.

The required revenue follows from how the recycling value and the revenue enter the decision. Because reuse only delays the
recycling value (Section~\ref{sec:required}), metal prices and recovery targets move the required revenue little. In this model the chemistries differ only in their metals, so the
similar required revenue of LFP and NMC packs does not show the effect of chemistry on ageing. The revenue enters through every year of the
second life, and the south-north gap in arbitrage revenue, a factor of \arbRatioNOtwoNOfourYtwentyfive{} between NO2 and NO4 in
\beYear{}, is in line with the split of the Nordic market after the energy crisis that the Introduction describes
\citep{Phan2026Divergence}.

The finding of \citet{Bach2025fair} that repurposing LFP packs will be economically viable for the coming decade agrees with the
results here in the reserve case at battery-only costs, but not with day-ahead arbitrage or under the new-pack cap at the price of
2025. Two explanations are possible, the valuation by the cost of a new battery and the fall in new-pack prices.
\citet{Bach2025fair} value storage by the cost of a new battery that would provide the same service, which this study applies only
under the new-pack cap. In addition, the price of new stationary storage packs fell by \parNewPackFallPct\% from 2024 to 2025
\citep{BNEF2025lithium}.
\citet{Zhuang2025technoeconomic} find that reuse is in general preferred over recycling for retired modules, with the revenue of
each application set as an input and the data of the battery passport assumed to be known. The results here show how such a
conclusion depends on the revenue of the local market, on the price of new packs and on what is known about each pack.
\citet{Janota2020second} report that frequency containment reserve is the most promising application of second-life
batteries, in line with the higher FCR-N than day-ahead revenue here. \citet{Lieskoski2024techno} find a selling
price of a repurposed pack of about
half the cost of a new pack, with new packs at 133 EUR per kWh in 2022, and a repurposing cost that a used pack could bear. At the 2025 price of new
stationary packs the same rule leaves no room for the repurposing cost of a pack at \reqSohEighty{}. \citet{Neubauer2015identifying}
find that the value of a used pack to its first owner is restricted mainly to the avoided costs at the end of its service, such as
extraction and recycling, and that diagnostic data are of value to repurposers, because they can avoid buying modules with faulty
cells. That value is a saving in cost, while this study measures the gain from sending each pack to the better pathway, so the two
values of battery data can add up. \citet{Park2026battery} describe the unreliable BMS reading as an information asymmetry of the
kind found in a market for lemons. A buyer who knows less about a used pack than its seller may then pay less for it, and better
data could correct this discount. In this model even a resale price with no used-product discount leaves the break-even state of health at
\ncNoDiscountBelfp{} for LFP packs and \ncNoDiscountBenmc{} for NMC packs (Figure~\ref{fig:levers}c). Better data on the
history of a pack would therefore not by itself make reuse beat recycling at a state of health of \reqSohEighty{} at the new-pack price of \ncYear{}.

Two of the results do not depend on Norway. The required revenue (Figure~\ref{fig:reserve}a) applies to any market, as
Section~\ref{sec:routing} notes. The new-pack cap (Figure~\ref{fig:levers}c) does not depend on the revenue,
only on the new-pack price, the used-product discount, the repurposing cost, the recycling value, the discount rate and the health and second-life length
of the pack. What is specific to Norway is the level of revenue, which follows the prices of the Nordic market and the rules of the
Nordic reserve market. Markets with larger daily price swings or higher reserve prices would move more packs above the break-even
state of health, as the DE-LU benchmark of Section~\ref{sec:required} shows for day-ahead arbitrage, while the new-pack cap would
apply there as well.

The study has several limits. First, both revenues rest on assumptions that favour reuse. Arbitrage assumes perfect daily
foresight, so its revenue is an upper bound. The reserve revenue assumes acceptance in every hour, sale of FCR-N only and full
availability, although it uses the median clearing price, which lies below the mean (Figure~\ref{fig:levers}a). Both revenues
ignore grid tariffs and fees, and the reserve revenue also ignores the energy that FCR-N moves. Stacking several revenue streams,
such as frequency containment reserve for disturbances (FCR-D) or the frequency restoration reserves, is not modelled and would
raise the revenue. Other streams can be placed against the required revenue of Figure~\ref{fig:reserve}a, but stacking cannot
lift the new-pack cap (Figure~\ref{fig:levers}c). Second, revenue and metal prices
of one year are held for the whole second life. The FCR-N revenue has already fallen since \resRevenuePeakYear{}
(Section~\ref{sec:reserve}). The FCR-N market is also small (Section~\ref{sec:reserve}), so the entry of batteries on a large scale could
lower its price. Few batteries have yet been prequalified for FCR-N in Norway, while in Sweden capacity prices have fallen as supply
grew (Section~\ref{sec:setting}). A revenue that falls each year
works against reuse, and Section~\ref{sec:sensitivity} shows how far the revenue can fall before a pack at \reqSohEighty{} no longer
beats recycling.

Third, the second-life fade is linear, does not depend on chemistry or duty and is taken from one modelled second life
\citep{Lieskoski2024techno}. In the ageing model cited in Section~\ref{sec:routing}, area regulation leads to a shorter second life
than self-consumption or fast charging \citep{CanalsCasals2019second}, so the effect of a reserve duty on the second life is
uncertain. A pack that starts its second life near or past the knee of its ageing curve would also fade faster than this line,
which shortens the second life and raises the break-even state of health. Figure~\ref{fig:dayahead}d and Supplementary Table~S4 report the second-life
length needed for reuse to beat recycling, so the results can be read for any length, including a longer life for one
chemistry than for the other. With FCR-N, the healthiest packs need less than the conservative length and the less healthy packs
need more (Section~\ref{sec:reserve}), so a knee early in the second life would remove the less healthy packs from reuse first.

Fourth, the recycling value is the market value of the recovered metals at the EU minimum recovery shares. Recyclers pay only part
of this value, and recycling an LFP pack can carry a net cost (Section~\ref{sec:recycling}), so the gross value favours recycling. The net value subtracts only
mechanical processing cost, so it remains an upper bound on what recycling returns. The repurposing and system costs come from one
study, whose new-pack price is that of 2022 \citep{Lieskoski2024techno}, while the new-pack price used here is that of 2025. The duties that a repurposer takes on
as a manufacturer under the Battery Regulation are not costed. Repurposing costs that fall with the price of new packs would leave
more room for reuse than Figure~\ref{fig:levers}c shows.

Fifth, the state-of-health distribution rests on 21 packs from one vehicle model, received by one operator, and the source states that it is unknown whether they represent the other
batteries of the operator \citep{Thorne2026endoflife}. The source does not state the chemistry of these packs, and the same
distribution is applied to both chemistries, so the shares of reused packs and the test values are illustrative. A modelled distribution for Ireland peaks at a state of health of 0.89 and 0.83 for vehicles disposed of at four and
nine years \citep{Fallah2024exploring}, above the Norwegian packs, and a healthier stock would raise both the shares of reused packs and the test values. The break-even state of
health and the required revenue do not depend on this distribution, while the test error is an assumption and the test is valued
gross of its cost. Finally, reuse in another vehicle, which is part of the further use reported for Norway
\citep{Thorne2026endoflife}, is not modelled, and each zone is treated on its own without transport of packs between zones.

\section{Conclusions and policy implications}

This study asks when a used electric vehicle battery is worth more as storage than as recovered metal, and what data on its health
add. At a state of health of \reqSohEighty{}, reuse needs a revenue of \reqGrosslfpEighty{} EUR per kWh and year for an LFP pack
and \reqGrossnmcEighty{} EUR for an NMC pack. Norwegian day-ahead arbitrage does not earn this revenue, while FCR-N earns it for the healthier packs at battery-only costs.
The \ncYear{} price of new stationary packs leaves room for reuse only above a state of health of \ncMainBelfp{}. These results
have five implications for policy.

First, access to state-of-health data improves the choice between reuse and recycling only where reuse is near
break-even. A test is worth \resTestlfp{} EUR per LFP
pack with reserve revenue at battery-only costs and nothing with day-ahead arbitrage over the conservative second life or under
the new-pack cap. Read-only access to state-of-health data, and later the battery passport, therefore add value in Norway, at the prices of \beYear{}, only
for packs that sell reserve capacity. Second, the technical rules of the
transmission system operators act as second-life policy. With perfect data, the power rule for limited energy reservoirs lowers the share of LFP
packs that reuse would take from \rsensNoReserveSharelfp\% to \resSharelfp\%, and a longer energy rule would lower it to
\rsensEnergyRuleSharelfp\%, so rules that are set for system security also decide how much of the battery stock can be reused.
Third, stricter recovery targets do not crowd out reuse. The 2031 targets change the required revenue by \rsensRecoveryDeltalfp{} to
\rsensRecoveryDeltanmc{} EUR per kWh and year, because reuse only delays the recycling value.

Fourth, the price of new batteries sets the window for reuse. Against a new stationary pack at the \ncYear{} price of
\parNewPackUsd{} USD per kWh, a pack at \reqSohEighty{} resells for less than its repurposing cost, so support for reuse would be best aimed at the healthiest
packs and at lowering the cost of repurposing, rather than at reuse as such. Finally, the net recycling value of an LFP pack in \beYear{} is
\recycleNetlfp{} EUR after mechanical processing cost, so producer responsibility schemes would have to carry this
cost for the many LFP packs that reuse does not take. These results describe what a firm acting alone on market prices would
do. Who carries the cost of packs that no pathway makes profitable depends on contracts, producer responsibility and access to battery data, which these results cannot show.

\section*{Data availability}

All data used are public or published. Day-ahead electricity prices of Norway and of Germany and Luxembourg are from the
Transparency Platform of the European Network of Transmission System Operators for Electricity (ENTSO-E,
\url{https://transparency.entsoe.eu}), imbalance prices from eSett (\url{https://www.esett.com}) and FCR-N capacity prices and
volumes from Statnett (\url{https://www.statnett.no}). Metal prices are from the United States Geological Survey
(\url{https://www.usgs.gov}) and the International Monetary Fund, retrieved from Federal Reserve Economic Data (FRED,
\url{https://fred.stlouisfed.org}), and exchange rates from the
European Central Bank (\url{https://www.ecb.europa.eu}). The laboratory cell data are the data release \citep{Severson2019data} of
\citet{Severson2019cycle} (\url{https://data.matr.io}). New-pack prices are from BloombergNEF (\url{https://about.bnef.com}), and
the state of health of end-of-life packs from \citet{Thorne2026endoflife}. Recovery targets are from the EU Battery Regulation
(\url{https://eur-lex.europa.eu}). Supplementary Table~S1 lists the coverage and resolution of each source. The model is also
available as an interactive app at \url{https://battery-routing.streamlit.app}, in which readers can set the pack, the market, the
costs and the ageing of the second life. Access is granted on request.

\bibliographystyle{elsarticle-harv}
\bibliography{references}
\clearpage


\section*{Supplementary material}

# Supplementary Materials for “Market rules and new-battery prices decide the value of used electric vehicle batteries”

## S1. Supplementary Materials and Methods

### *S1.1. Data sources*

Table S1 lists the 12 public or published data sources of the study and, in its last row, the parameters of the model. The day-ahead prices cover every hour from 1 January 2015 to 11 November 2026 without gaps. From 21 February 2025, the source reports 15-minute values for the Norwegian bidding zones NO1 to NO5. These values equal the hourly price until the quarter-hourly day-ahead market started on 1 October 2025 (local time) (ENTSO-E, 2026), and the main analysis averages them to the hour. In the imbalance prices, settlement periods are 60 minutes until 22 May 2023 and 15 minutes from that day (eSett, 2026). The prices and volumes of frequency containment reserve for normal operation (FCR-N) are those of the day-ahead auction (Statnett, 2026). They start in May 2019, and the yearly reserve revenue covers the full years from 2020, with 2026 as a partial year. The routing model covers 2021 to 2025, the years for which metal prices are available.

### *S1.2. Spread of state of health in laboratory cells*

The laboratory data contain commercial lithium iron phosphate (LFP) cells of one type that were cycled at 30 degrees Celsius with identical discharge but under different fast-charging conditions (Severson et al., 2019a). We count 140 cells in the three released batch files (Severson et al., 2019b). Following the cleaning rules of the original authors, 11 cells that never reached 0.80 of the nominal capacity or were noisy are dropped and 5 continued cells are joined to their first part. This leaves 124 cells with 69 distinct protocol labels, while the original study reports 72 charging conditions (Severson et al., 2019a). State of health is the discharge capacity over the nominal capacity of 1.1 Ah (Severson et al., 2019a). Rows with a state of health outside 0.5 to 1.2, mostly a zero capacity on the first cycle, and rows that differ by more than 0.05 from the centred rolling median of the same cell over 11 cycles are removed, 56 rows in all. With thresholds of 0.03 and 0.08 for the second rule, none of the reported statistics change.

The cycle count alone does not reveal the state of health when the charging history differs (Figure S1). The cycle life ranges from 148 to 2237 cycles, with a median of 736. At cycle 500, 27% of the cells have already reached the end of test at a state of health of 0.80, and the cells still cycling range from 0.83 to 0.97 in state of health between the 5th and the 95th percentile. This spread is measured on laboratory cells of one type, not on field packs, and it does not enter the routing model.

### *S1.3. Winning pathway by zone and year*

To show where reuse can beat recycling with day-ahead arbitrage, the routing model is solved for each chemistry, bidding zone and year, with gross recycling value and net of mechanical processing cost (Figure S2). A zone-year is one bidding zone in one year. Each square of the figure gives the share of end-of-life packs for which reuse beats recycling, in percent and rounded, so a square in which reuse beats recycling for fewer than 0.5% of packs prints 0. A zone-year in which neither pathway is profitable for any pack is grey, even when it holds packs for which reuse loses less than recycling. The partial year 2026 is drawn with

the metal prices of 2025 and is left out of the results. The highest price that a repurposer can pay for a pack equals its reuse value, which includes the recycling value received when the second life ends (Table S3). This recycling value is 89 EUR for an LFP pack and 728 EUR for a nickel manganese cobalt (NMC) pack before processing cost, and $-415$ EUR and 322 EUR net of mechanical processing cost.

Over the 5 full years, with gross recycling value, reuse beats recycling for some packs in 1 of the 25 LFP and 1 of the 25 NMC zone-years, both in NO2 in 2022, for 0.7% of LFP packs and less than 0.1% of NMC packs. Net of processing cost, recycling an LFP pack has a negative value in 4 of the 5 years, and no pathway is profitable for any LFP pack in 20 of the 25 LFP zone-years. The grey zone-years include NO1 and NO2 in 2025, which hold a few packs for which reuse loses less than recycling, although the value of reuse is still negative (main text, Section 4.1).

### *S1.4. State-of-health distribution of end-of-life packs*

The main results assume one distribution of the state of health of end-of-life packs. To check this choice, the reserve case is solved over a grid of means and standard deviations of that distribution (Table S11). Across the grid, reuse beats recycling for 1% to 94% of LFP packs, and a test is worth 0 to 448 EUR per LFP pack. The break-even state of health does not depend on this distribution, and the value of a test is highest when the break-even state of health lies near its middle.

# Supplementary Figures

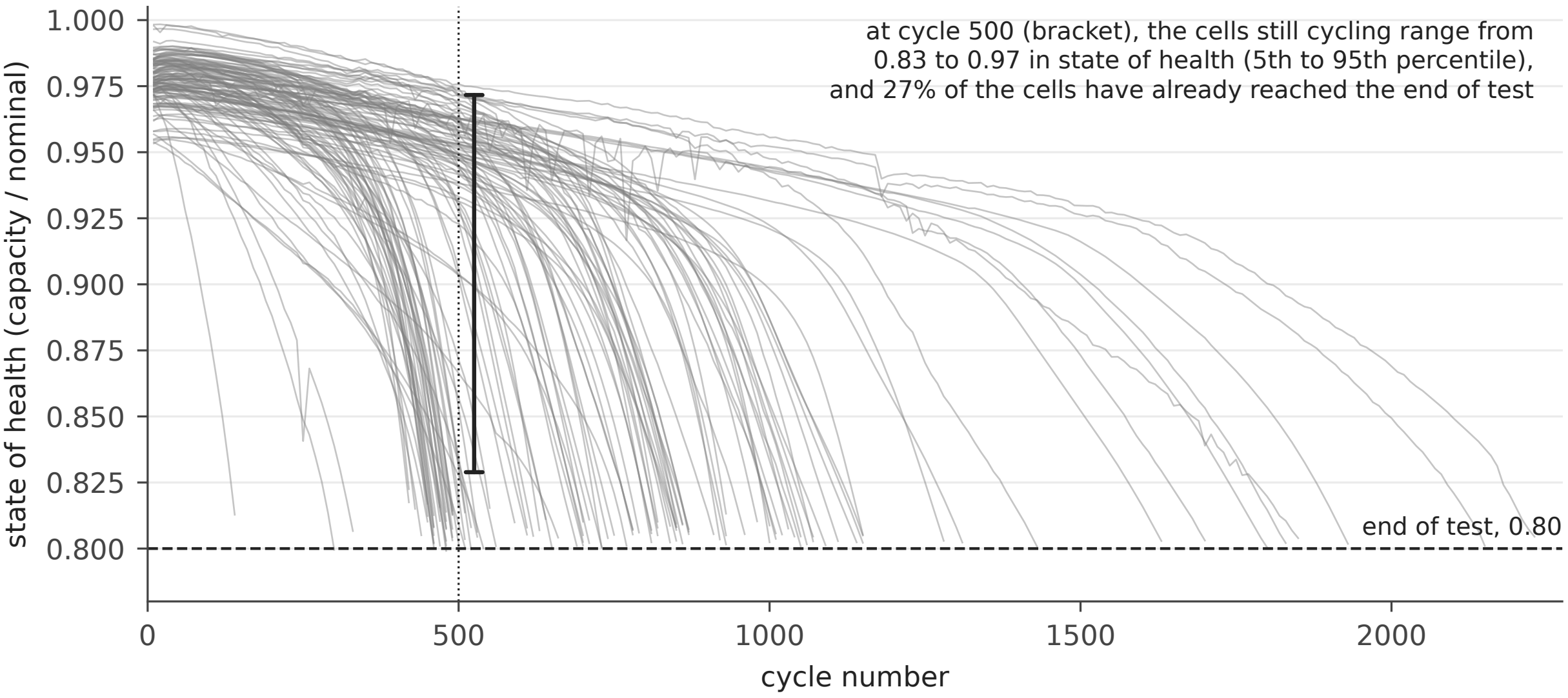


Figure S1: State of health against cycle number for the 124 LFP cells (grey lines), charged under different fast-charging conditions. Dashed line, end of test at a state of health of 0.80. Dotted line and bracket, cycle 500 and the 5th to 95th percentile of the state of health of the cells still cycling there. LFP, lithium iron phosphate.

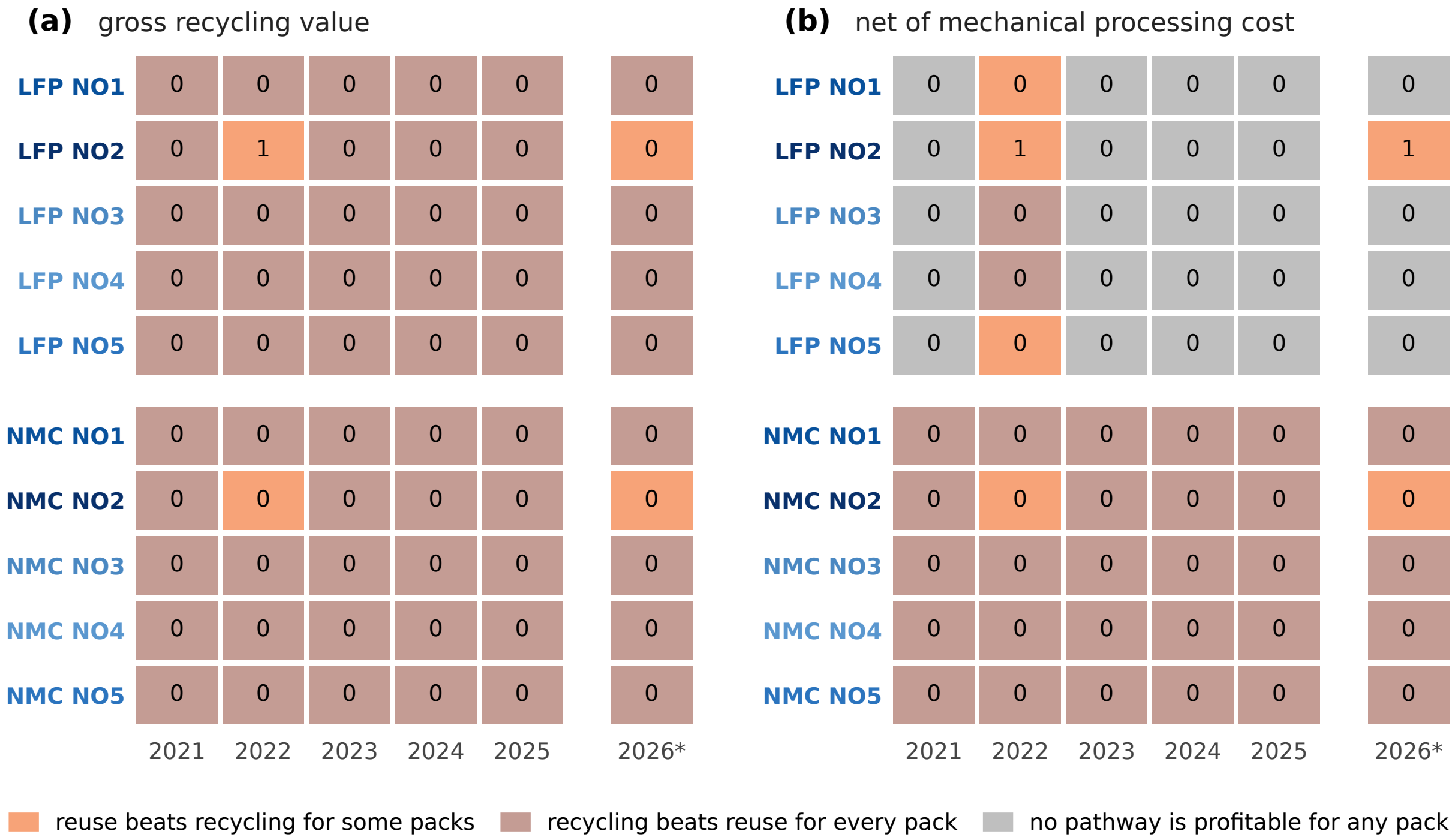


Figure S2: Winning end-of-life pathway with day-ahead arbitrage revenue, by chemistry, bidding zone and year, with gross recycling value (a) and net of mechanical processing cost (b). Numbers give the share of packs for which reuse beats recycling, in percent, so a share below 0.5% prints as 0. Orange, reuse beats recycling for some packs. Brown, recycling beats reuse for every pack. Grey, neither pathway is profitable for any pack. *2026, partial year. Battery-only costs, upper bound on day-ahead revenue, conservative second life of 3.5 years, repurposing cost 32.75 EUR per kWh. EUR, euro. LFP, lithium iron phosphate. NMC, nickel manganese cobalt.

## Supplementary Tables

Table S1: Data sources of the study. Coverage is the period or size of the data after cleaning. NO1 to NO5, the Norwegian bidding zones. FCR-N, frequency containment reserve for normal operation. LFP, lithium iron phosphate.

| data | coverage | resolution | used for |
| --- | --- | --- | --- |
| Day-ahead prices, NO1 to NO5 (ENTSO-E, 2026) | 2015-01-01 to 2026-11-11, 103,991 hours per zone | Hourly, quarter-hourly market from 1 October 2025 (local time) | Arbitrage value |
| Day-ahead prices, Germany and Luxembourg (DE-LU) (ENTSO-E, 2026) | 2017-11-30 to 2025-12-31 | Hourly, quarter-hourly market from 1 October 2025 (local time) | Benchmark outside Norway |
| Single imbalance prices, NO1 to NO5 (eSett, 2026) | 2021-11-01 to 2026-11-28 | 60 minutes, 15 minutes from 22 May 2023 | Value on the imbalance price |
| FCR-N capacity prices and volumes, NO1 to NO5 (Statnett, 2026) | 2019-05-07 to 2026-12-01 | Hourly | Reserve revenue and market size |
| Lithium carbonate and cobalt prices (U.S. Geological Survey, 2026) | 2021 to 2025 | Annual | Recycling value |
| Nickel price (International Monetary Fund, 2026c) | 2021 to 2025 | Monthly | Recycling value |
| Copper and aluminium prices (International Monetary Fund, 2026a,b) | 2021 to 2025 | Monthly | Recycling value with current collectors |
| United States dollar to euro exchange rate (European Central Bank, 2026) | 2021 to 2025 | Annual | Recycling value and new-pack price |
| Recovery targets for lithium, cobalt and nickel (European Parliament and Council of the European Union, 2023) | | Targets for 31 December 2027 | Recycling value |
| Prices of new stationary storage packs and of all new packs in 2025 (BloombergNEF, 2025) | | Annual average | New-pack cap |
| Cycling records of LFP cells (Severson et al., 2019a,b) | 124 cells, 100,445 cycles | Per cycle | Spread of state of health |
| State of health of 21 end-of-life packs of one vehicle model (Thorne et al., 2026) | | One sample | Spread of end-of-life state of health |
| Cost, ageing and pack parameters | | One value with a range | Routing model |

Table S2: Arbitrage revenue per kWh of usable capacity and year under perfect foresight and under a rule that repeats the previous day's optimal schedule, by bidding zone, with the break-even state of health in 2025 under each strategy. Gross recycling value, battery-only costs, repurposing cost 32.75 EUR per kWh. A dash marks a case in which reuse never beats recycling. EUR, euro. LFP, lithium iron phosphate. NMC, nickel manganese cobalt.

| | | EUR per kWh and year | | | | | break-even, 2025 | |
|---|---|---|---|---|---|---|---|---|
| zone | strategy | 2021 | 2022 | 2023 | 2024 | 2025 | LFP | NMC |
| NO1 | perfect foresight | 7.6 | 18.7 | 9.5 | 10.4 | 15.5 | – | – |
| | previous day | 3.6 | 8.3 | 5.1 | 5.6 | 9.5 | – | – |
| NO2 | perfect foresight | 6.8 | 23.6 | 11.6 | 12.2 | 15.6 | – | – |
| | previous day | 3.2 | 11.4 | 6.2 | 6.7 | 10.9 | – | – |
| NO3 | perfect foresight | 4.7 | 10.0 | 6.4 | 5.3 | 6.7 | – | – |
| | previous day | 1.9 | 2.5 | 2.4 | 1.7 | 1.7 | – | – |
| NO4 | perfect foresight | 3.9 | 5.9 | 4.6 | 3.2 | 3.6 | – | – |
| | previous day | 1.6 | 2.4 | 1.6 | 0.7 | 0.9 | – | – |
| NO5 | perfect foresight | 7.1 | 17.6 | 8.0 | 7.4 | 9.1 | – | – |
| | previous day | 3.3 | 7.9 | 3.9 | 3.6 | 4.2 | – | – |

Table S3: Highest price in EUR a repurposer can pay for a 50 kWh pack in 2025 without loss, with day-ahead arbitrage revenue, by chemistry, bidding zone and state of health. A negative value means that the repurposer cannot pay anything. Gross recycling value, battery-only costs, repurposing cost 32.75 EUR per kWh. EUR, euro. LFP, lithium iron phosphate. NMC, nickel manganese cobalt.

| | | state of health at end of first life | | | | | | | |
|---|---|---|---|---|---|---|---|---|---|
| chemistry | zone | 0.60 | 0.65 | 0.70 | 0.75 | 0.80 | 0.85 | 0.90 | 0.95 |
| LFP | NO1 | −1,549 | −1,343 | −1,135 | −925 | −713 | −499 | −282 | −64 |
| LFP | NO2 | −1,549 | −1,341 | −1,130 | −918 | −703 | −486 | −268 | −47 |
| LFP | NO3 | −1,549 | −1,476 | −1,403 | −1,330 | −1,257 | −1,184 | −1,110 | −1,035 |
| LFP | NO4 | −1,549 | −1,523 | −1,499 | −1,475 | −1,451 | −1,428 | −1,405 | −1,382 |
| LFP | NO5 | −1,549 | −1,440 | −1,330 | −1,220 | −1,109 | −997 | −885 | −771 |
| NMC | NO1 | −909 | −745 | −576 | −403 | −224 | −42 | 145 | 335 |
| NMC | NO2 | −909 | −743 | −572 | −395 | −215 | −30 | 159 | 352 |
| NMC | NO3 | −909 | −878 | −844 | −808 | −768 | −727 | −683 | −636 |
| NMC | NO4 | −909 | −925 | −940 | −952 | −962 | −971 | −978 | −982 |
| NMC | NO5 | −909 | −842 | −771 | −698 | −621 | −541 | −458 | −372 |

Table S4: Second-life length in years needed for reuse to beat recycling in 2025, by revenue, bidding zone, chemistry and state of health at the end of the first life. Day-ahead, upper bound on arbitrage revenue. FCR-N, frequency containment reserve for normal operation at the median hourly price, the same in every zone. Over 30, no length up to 30 years makes reuse beat recycling. Gross recycling value, battery-only costs, repurposing cost 32.75 EUR per kWh. EUR, euro. LFP, lithium iron phosphate. NMC, nickel manganese cobalt.

| | | LFP, state of health | | | NMC, state of health | | |
|---|---|---|---|---|---|---|---|
| revenue | zone | 0.70 | 0.80 | 0.90 | 0.70 | 0.80 | 0.90 |
| day-ahead | NO1 | 17.7 | 8.0 | 4.9 | 24.4 | 10.5 | 6.2 |
| | NO2 | 17.4 | 7.9 | 4.8 | 23.8 | 10.3 | 6.1 |
| | NO3 | over 30 | over 30 | over 30 | over 30 | over 30 | over 30 |
| | NO4 | over 30 | over 30 | over 30 | over 30 | over 30 | over 30 |
| | NO5 | over 30 | 23.9 | 13.3 | over 30 | over 30 | over 30 |
| FCR-N | all | 4.4 | 2.0 | 1.3 | 4.7 | 2.2 | 1.4 |

Table S5: Break-even state of health, share of end-of-life packs for which reuse beats recycling and reuse value of a pack with a state of health of 0.80 in NO2 in 2025, with day-ahead arbitrage revenue under perfect foresight, when one setting of the reuse value changes at a time. Gross recycling value, battery-only costs. The discount rates of 5% and 12% and the depths of discharge of 0.5 and 0.8 are assumptions. Repurposing per remaining kWh, repurposing cost charged on the remaining rather than the nominal capacity. EUR, euro. LFP, lithium iron phosphate. NMC, nickel manganese cobalt.

| | break-even health | | packs reused (%) | | value at 0.80 (EUR) | |
|---|---|---|---|---|---|---|
| setting | LFP | NMC | LFP | NMC | LFP | NMC |
| main model | – | – | 0 | 0 | −703 | −215 |
| no operating cost | 0.94 | – | 0 | 0 | −597 | −109 |
| discount rate 5% | 0.95 | – | 0 | 0 | −643 | −104 |
| discount rate 12% | – | – | 0 | 0 | −775 | −345 |
| second life ends at 0.50 | 0.93 | – | 0 | 0 | −444 | −17 |
| second life of 6 years | 0.85 | 0.90 | 1 | 0 | −215 | 188 |
| second life of 10 years | 0.76 | 0.81 | 10 | 4 | 404 | 700 |
| repurposing 27.2 EUR/kWh | 0.92 | – | 0 | 0 | −426 | 63 |
| repurposing 38.3 EUR/kWh | – | – | 0 | 0 | −981 | −492 |
| repurposing per remaining kWh | – | – | 0 | 0 | −376 | 113 |
| depth of discharge 0.5 | – | – | 0 | 0 | −848 | −359 |
| depth of discharge 0.8 | 0.89 | 0.93 | 0 | 0 | −414 | 74 |

Table S6: Scenario sweep of the uncertain settings of the reuse value in 2025, with day-ahead arbitrage revenue under perfect foresight. In each of 1,000 draws, five settings are drawn uniformly and independently. The repurposing cost runs from 27.2 to 38.3 EUR per kWh, the discount rate from 5% to 12% and the state of health that ends the second life from 0.50 to 0.60. The fade rate runs from 0.020 to 0.057 per year and the O&M cost from 1.5 to 4.5 EUR per kW and year. Median and range from the 5th to the 95th percentile of the break-even state of health, the share of end-of-life packs for which reuse beats recycling and the value of a test with error 0.03, and the share of draws in which reuse beats recycling for some pack. A dash marks a percentile at which reuse never beats recycling. EUR, euro. LFP, lithium iron phosphate. NMC, nickel manganese cobalt. O&M, operation and maintenance.

| chemistry | zone | break-even health | packs reused (%) | test (EUR) | draws with reuse (%) |
| --- | --- | --- | --- | --- | --- |
| LFP | NO1 | 0.85 [0.73, –] | 1 [0, 20] | 1 [0, 58] | 85 |
| LFP | NO2 | 0.85 [0.72, –] | 1 [0, 20] | 1 [0, 62] | 87 |
| LFP | NO3 | – [–, –] | 0 [0, 0] | 0 [0, 0] | 0 |
| LFP | NO4 | – [–, –] | 0 [0, 0] | 0 [0, 0] | 0 |
| LFP | NO5 | – [0.92, –] | 0 [0, 0] | 0 [0, 0] | 8 |
| NMC | NO1 | 0.92 [0.77, –] | 0 [0, 9] | 0 [0, 19] | 60 |
| NMC | NO2 | 0.91 [0.77, –] | 0 [0, 9] | 0 [0, 20] | 62 |
| NMC | NO3 | – [–, –] | 0 [0, 0] | 0 [0, 0] | 0 |
| NMC | NO4 | – [–, –] | 0 [0, 0] | 0 [0, 0] | 0 |
| NMC | NO5 | – [–, –] | 0 [0, 0] | 0 [0, 0] | 1 |

Table S7: Arbitrage revenue per kWh of usable capacity and year in 2025 on the day-ahead and imbalance prices, with perfect foresight (known) and with a rule that repeats the previous day's optimal schedule (repeat), share of the imbalance revenue with foresight that comes from the ten best days, and break-even state of health of an LFP pack under each price and strategy. Gross recycling value, battery-only costs, repurposing cost 32.75 EUR per kWh. A dash marks a case in which reuse never beats recycling. imb., imbalance. EUR, euro. LFP, lithium iron phosphate.

| | day-ahead | | imbalance | | | break-even health, LFP | | |
| --- | --- | --- | --- | --- | --- | --- | --- | --- |
| zone | known | repeat | known | repeat | top 10 days | day-ahead | imb. known | imb. repeat |
| NO1 | 15.5 | 9.5 | 23.5 | 7.2 | 14% | – | 0.84 | – |
| NO2 | 15.6 | 10.9 | 24.0 | 7.9 | 14% | – | 0.84 | – |
| NO3 | 6.7 | 1.7 | 38.7 | 2.2 | 57% | – | 0.74 | – |
| NO4 | 3.6 | 0.9 | 43.8 | 0.9 | 52% | – | 0.73 | – |
| NO5 | 9.1 | 4.2 | 19.1 | 3.7 | 20% | – | 0.91 | – |

Table S8: Reserve-case routing results in 2025 when one setting changes at a time, in four groups, (1) the market and its rules, (2) the battery, (3) costs and policy and (4) data. Revenue, frequency containment reserve for normal operation (FCR-N) revenue per kWh of usable capacity in the first year. Break-even health and packs reused as in Table 2 of the main text. Test, value of a state-of-health test with error 0.03 per pack, against routing without data or, in the last row, against the state of health reported by the battery management system (BMS) with error 0.08. Priced against new packs, reuse value under the new-pack cap (Table S9). SoH, state of health. Gross recycling value, battery-only costs, conservative second life of 3.5 years, repurposing cost 32.75 EUR per kWh unless changed. EUR, euro. LFP, lithium iron phosphate. NMC, nickel manganese cobalt. USD, United States dollar.

| | revenue | break-even health | | packs reused (%) | | test (EUR) | |
| --- | --- | --- | --- | --- | --- | --- | --- |
| setting | (EUR) | LFP | NMC | LFP | NMC | LFP | NMC |
| reserve case, median price | 46 | 0.72 | 0.73 | 21 | 19 | 128 | 104 |
| mean price | 62 | 0.69 | 0.69 | 33 | 31 | 328 | 293 |
| revenue falls 10% a year | 46 | 0.73 | 0.74 | 19 | 16 | 85 | 64 |
| revenue falls 20% a year | 46 | 0.74 | 0.76 | 15 | 12 | 50 | 32 |
| available 90% of hours | 41 | 0.74 | 0.75 | 17 | 14 | 84 | 64 |
| no power reserved | 61 | 0.69 | 0.70 | 33 | 31 | 322 | 287 |
| energy rule of 1.5 hours | 41 | 0.74 | 0.75 | 17 | 14 | 82 | 62 |
| power 0.25 kW per kWh | 31 | 0.78 | 0.80 | 7 | 5 | 21 | 13 |
| depth of discharge 0.5 | 46 | 0.75 | 0.76 | 14 | 12 | 62 | 45 |
| depth of discharge 0.8 | 46 | 0.69 | 0.70 | 32 | 31 | 310 | 276 |
| second life ends at 0.50 | 46 | 0.64 | 0.65 | 53 | 49 | 327 | 360 |
| second life of 10 years | 46 | 0.65 | 0.65 | 52 | 51 | 556 | 571 |
| repurposing 38.3 EUR/kWh | 46 | 0.74 | 0.75 | 15 | 13 | 81 | 63 |
| discount rate 12% | 46 | 0.73 | 0.74 | 19 | 15 | 96 | 67 |
| 2031 recovery targets | 46 | 0.72 | 0.73 | 21 | 18 | 126 | 100 |
| copper and aluminium recycled | 46 | 0.72 | 0.73 | 20 | 18 | 122 | 99 |
| priced against new packs | 46 | 0.90 | – | 0 | 0 | 0 | 0 |
| mean end-of-life SoH 0.60 | 46 | 0.72 | 0.73 | 9 | 7 | 39 | 31 |
| mean end-of-life SoH 0.70 | 46 | 0.72 | 0.73 | 40 | 37 | 325 | 272 |
| test against BMS reading | 46 | 0.72 | 0.73 | 21 | 19 | 65 | 56 |

Table S9: Bid for a used pack under the new-pack cap in 2025, by setting, with the symbols of equation (5) of the main text. New pack, $C_N$ in USD per kWh. $K_H$, at a state of health of 0.80. Resale, $K_U K_H C_N$ in EUR per kWh of nominal capacity, with $K_U = 0.75$. Bid, resale price minus the repurposing cost of 32.75 EUR per kWh unless changed. Break-even health, lowest state of health at which the bid is at least the gross recycling value; a dash marks none up to 0.95. New pack needed, new-pack price in USD per kWh at which a pack at 0.80 would beat recycling. Repurposing 27.2, the low repurposing cost in EUR per kWh. Both packs fade at the same rate to a state of health of 0.60, with a second life of 3.5 years from 0.80 unless changed. EUR, euro. LFP, lithium iron phosphate. NMC, nickel manganese cobalt. USD, United States dollar.

| | new pack | at state of health 0.80 | | | break-even health | | new pack needed | |
|---|---|---|---|---|---|---|---|---|
| setting | (USD/kWh) | $K_H$ | resale | bid | LFP | NMC | LFP | NMC |
| stationary pack, 2025 | 70 | 0.49 | 22.6 | −10.1 | 0.90 | – | 107 | 146 |
| stationary pack, 2024 | 127 | 0.49 | 41.2 | 8.4 | 0.77 | 0.83 | 107 | 146 |
| all packs, 2025 | 108 | 0.49 | 34.9 | 2.2 | 0.80 | 0.87 | 107 | 146 |
| no used discount | 70 | 0.49 | 30.2 | −2.6 | 0.83 | 0.91 | 80 | 110 |
| repurposing 27.2 | 70 | 0.49 | 22.6 | −4.6 | 0.86 | – | 90 | 129 |
| 10-year life | 70 | 0.57 | 26.6 | −6.1 | 0.88 | – | 91 | 124 |

Table S10: Expected loss per misrouted pack in the reserve case in 2025, (a) for a pack that is reused although recycling is worth more and (b) for a pack that is recycled although reuse is worth more, each averaged over the packs of that kind. FCR-N revenue at the median hourly price, battery-only costs, repurposing cost 32.75 EUR per kWh. EUR, euro. FCR-N, frequency containment reserve for normal operation. LFP, lithium iron phosphate. NMC, nickel manganese cobalt.

| | | loss per misrouted pack (EUR) | |
|---|---|---|---|
| chemistry | scenario | (a) reused, should be recycled | (b) recycled, should be reused |
| NMC | gross | 1,130 | 642 |
| NMC | net | 1,131 | 675 |
| LFP | gross | 1,133 | 692 |
| LFP | net | 1,134 | 740 |

Table S11: Share of end-of-life packs for which reuse beats recycling and value of a state-of-health test in the reserve case in 2025, by mean and standard deviation (sd) of the state-of-health distribution of end-of-life packs. FCR-N revenue at the median hourly price, the same in every zone, gross recycling value, battery-only costs, repurposing cost 32.75 EUR per kWh, test error 0.03. *Setting of the main results. EUR, euro. FCR-N, frequency containment reserve for normal operation. LFP, lithium iron phosphate. NMC, nickel manganese cobalt.

| | | LFP | | NMC | |
|---|---|---|---|---|---|
| sd | mean | reuse (%) | test (EUR) | reuse (%) | test (EUR) |
| 0.05 | 0.60 | 1 | 0 | 0 | 0 |
| | 0.65 | 8 | 12 | 6 | 7 |
| | 0.70 | 33 | 117 | 28 | 84 |
| | 0.75 | 72 | 88 | 66 | 111 |
| | 0.80 | 94 | 8 | 92 | 11 |
| 0.089 | 0.60 | 9 | 39 | 7 | 31 |
| | 0.65* | 21 | 128 | 19 | 104 |
| | 0.70 | 40 | 325 | 37 | 272 |
| | 0.75 | 62 | 269 | 59 | 292 |
| | 0.80 | 80 | 109 | 78 | 121 |
| 0.12 | 0.60 | 16 | 123 | 15 | 103 |
| | 0.65 | 28 | 250 | 25 | 212 |
| | 0.70 | 42 | 448 | 39 | 387 |
| | 0.75 | 57 | 389 | 55 | 408 |
| | 0.80 | 71 | 226 | 69 | 241 |


\end{document}